# Context-Conditioned Multimodal Transformer With Water-Balance Dynamics for Multi-Depth Soil Moisture Estimation on a 10-m Grid

Nuo Xu, Andre Daccache, and Arman Ahmadi

Nuo Xu and Andre Daccache are with the Department of Biological and Agricultural Engineering, University of California, Davis, CA 95616, USA (e-mail: adaccache@ucdavis.edu).

Arman Ahmadi is with the Department of Environmental Science, Policy, and Management, University of California, Berkeley, CA 94720, USA.

*(Corresponding author: Andre Daccache.)*

### Abstract

Soil moisture (SM) across the soil profile controls plant water availability, agricultural drought and land–atmosphere exchanges. Yet fine-grid estimates below the surface remain difficult to obtain because satellite measurements primarily sense near-surface conditions and in situ profiles are spatially sparse. We propose a context-conditioned multimodal Transformer with water-balance dynamics (CCMT-WB) for SM estimation at 5, 20 and 50 cm on a nominal 10-m grid. Piecewise-linear feature embeddings and a meteorological Transformer represent asynchronous radar and optical–thermal observations and 365 daily steps of precipitation, reference evapotranspiration, air temperature and SMAP Level-4 SM anomalies. Sentinel-1/2 image tokens retain the center pixel and summarize its spatial neighborhood, while static environmental attributes condition attention to the dynamic inputs. Out-of-fold shallow predictions support deeper retrievals. A differentiable, soil-conditioned snow and two-store branch supplies a residual within the same network. The method is compared with random forest (RF) and XGBoost and with its backbone without the branch at test sites at least 10 km from every training site. CCMT-WB attains test root-mean-square errors of 0.0784, 0.0829 and 0.0976 $m^3/m^3$ at 5, 20 and 50 cm, compared with 0.0788, 0.0869 and 0.1004 for RF and 0.0793, 0.0857 and 0.1003 for XGBoost; only the difference from RF at 20 cm is significant, and at 5 and 20 cm CCMT-WB follows short-term changes significantly better than both tree baselines. Against a control with the same second training stage without the branch, the most consistent benefit of the branch is in the within-station SM dynamics at 50 cm.

## I. Introduction

Soil moisture (SM) regulates the partitioning of rainfall into infiltration and runoff, constrains evapotranspiration and land–atmosphere coupling, and is central to agricultural drought and irrigation management [1], [2], [3]. Operational satellite products remain much coarser than the field scale at which these decisions are made: the Soil Moisture Active Passive (SMAP) and Soil Moisture and Ocean Salinity (SMOS) missions and the Advanced Scatterometer (ASCAT) observe at kilometer-to-tens-of-kilometers scales, and the European Space Agency Climate Change Initiative (ESA CCI) product and land reanalyses provide long records at similar resolution [4], [5], [6], [7], [8]. Recent products narrow the gap to 1 km globally or tens of meters regionally, including SMAP/Sentinel-1, global machine-learning products, SMAP-HydroBlocks and S2MP [9], [10], [11], [12], [13], [14], [15], [16].

Fine-scale retrieval is not limited only by observation resolution. Sentinel-1 provides C-band backscatter sampled on a 10-m grid and Sentinel-2 provides 10–20 m reflectance, but neither observable determines SM on its own. Backscatter responds to dielectric conditions while remaining sensitive to vegetation and roughness [17], [18]. Optical–thermal observations describe vegetation and surface-moisture status only indirectly and only under clear sky [19]. Field-scale retrieval from these sensors therefore combines measurements with different physics, noise structures, native resolutions and acquisition times. A second difficulty is environmental heterogeneity: soil texture and climate influence the spatial patterns and variability of SM [20], [21]. The representation adopted here keeps the measurement organization explicit and lets static context condition how dynamic observations are interpreted, rather than treating every predictor as interchangeable.

Site-independent SM estimation must transfer relationships learned from spatially clustered measurements to unfamiliar environments [22]. Pooled accuracy, temporal variability and moisture-range fidelity describe complementary aspects of this transfer [23]. Tree ensembles provide strong baselines for tabular prediction [24], [25], while geographic and temporal separation influence the apparent benefit of satellite inputs [26]. Surface observations also inform deeper moisture through filtering, assimilation and statistical inference [27], [28], [29], motivating a surface-to-depth prediction pathway alongside daily water-storage dynamics.

Attention-based architectures offer a way to organize these heterogeneous inputs. Feature tokenization supports tabular prediction [30], [31], and attention-based fusion of synthetic aperture radar (SAR) and optical images has been used for land-cover classification [32]. Multisensor and Sentinel-1 sequence models have also been developed for SM retrieval [33], [34]. Here asynchronous satellite observations, Sentinel-1/2 image patches and a regular daily meteorological sequence are represented separately before a shared encoder. Each $31 \times 31$-cell patch yields two image tokens, one encoding its center pixel and one pooling the patch by attention after mask-aware convolutions. The 14 most recent days of the sequence also enter as individual daily tokens. Persistent soil, terrain, land-cover and climate attributes form a query that conditions the interpretation of those dynamic inputs. Deeper targets additionally receive predicted shallower states obtained by out-of-fold stacking [35]: 5 cm at 20 cm, and 5 and 20 cm at 50 cm.

Differentiable modeling integrates learned components and process equations in a framework that supports gradient-based optimization [36]. Feng et al. [37] developed regionalized, differentiable Hydrologiska Byråns Vattenbalansavdelning (HBV) models with neural parameterizations for hydrologic prediction. Li et al. [38] jointly optimized a neural network and a differentiable water cloud model for SM retrieval, whereas Koppa et al. [39] embedded an offline-trained evaporative-stress model in a daily process model. Here, process equations remain in the prediction path, allowing effective storage parameters to be learned from the SM objective. A soil-conditioned recurrence constrains how precipitation, snowmelt and evaporative demand update effective stores, and a learned readout connects these states to the SM prediction. A small head maps four process features and eight SMAP anomaly features to a residual, which is added to the Transformer estimate within one network. After training the Transformer, a fresh water-balance branch is introduced with a zero-initialized residual output, so joint training begins at the estimate of the trained Transformer.

This paper introduces CCMT-WB, a unified estimator connecting multisensor spatial context, daily meteorological memory and explicit water-storage dynamics; CCMT denotes the same network without the water-balance branch. Its main components are a center-preserving image representation, context-conditioned multimodal attention, stacked shallow-to-deep prediction and a learnable water-balance residual. A change-aware training objective complements the error in absolute SM with the error in changes between successive observations at the same station. The experiments compare the full method with random forest (RF) and XGBoost and assess the water-balance branch against a control that receives the same second training stage without the branch. The OASM-10 data product is described in a separate data-descriptor manuscript currently under review; the present paper develops and evaluates the estimation method.

# II. Study Area and Data

## A. In Situ Soil Moisture Data

The targets are volumetric SM in $m^3/m^3$ at nominal depths of 5, 20 and 50 cm. Fig. 1 shows the site distributions at the three depths, and Table I summarizes the training-set out-of-fold (OOF) and test cohorts. The measurements come from the International Soil Moisture Network (ISMN) [22], which contributes 81% of the records at 5 cm, 68% at 20 cm and 59% at 50 cm from 50 of its networks, and from station networks and research sites whose operators publish their data themselves: the Montana Mesonet [40], TexMesonet [41], Wisconet [42], the CEMADEN network in the Brazilian semiarid region [43], [44], the Iowa Flood Center hydrostations [45], Choptank [46], HJ Andrews [47], St. Denis [48], Hohes Holz [49], Val Mazia [50], 13 flux-tower sites of TERN/OzFlux [51] (data from https://data.ozflux.org.au and https://portal.tern.org.au), the JapanFlux2024 sites Teshio and Nishikoma [52], [53], [54], stations on the Tibetan Plateau [55] and in the Heihe River Basin [56], [57], Quzhou [58], Genhe and Saihanba [59], Petrolina [60] and three INCOMPASS stations in India [61]. Supplementary Text S1 lists the ISMN networks and the rules that assign sensors to the nominal depths. Each record is the reading of one sensor at the nominal depth, without vertical interpolation, and is paired with a Sentinel-1 acquisition within ±12 h at 5 cm and ±24 h at 20 and 50 cm; the record keeps the measurement time. Station identifiers and colocated probes are resolved at the physical-site level before assigning data roles.

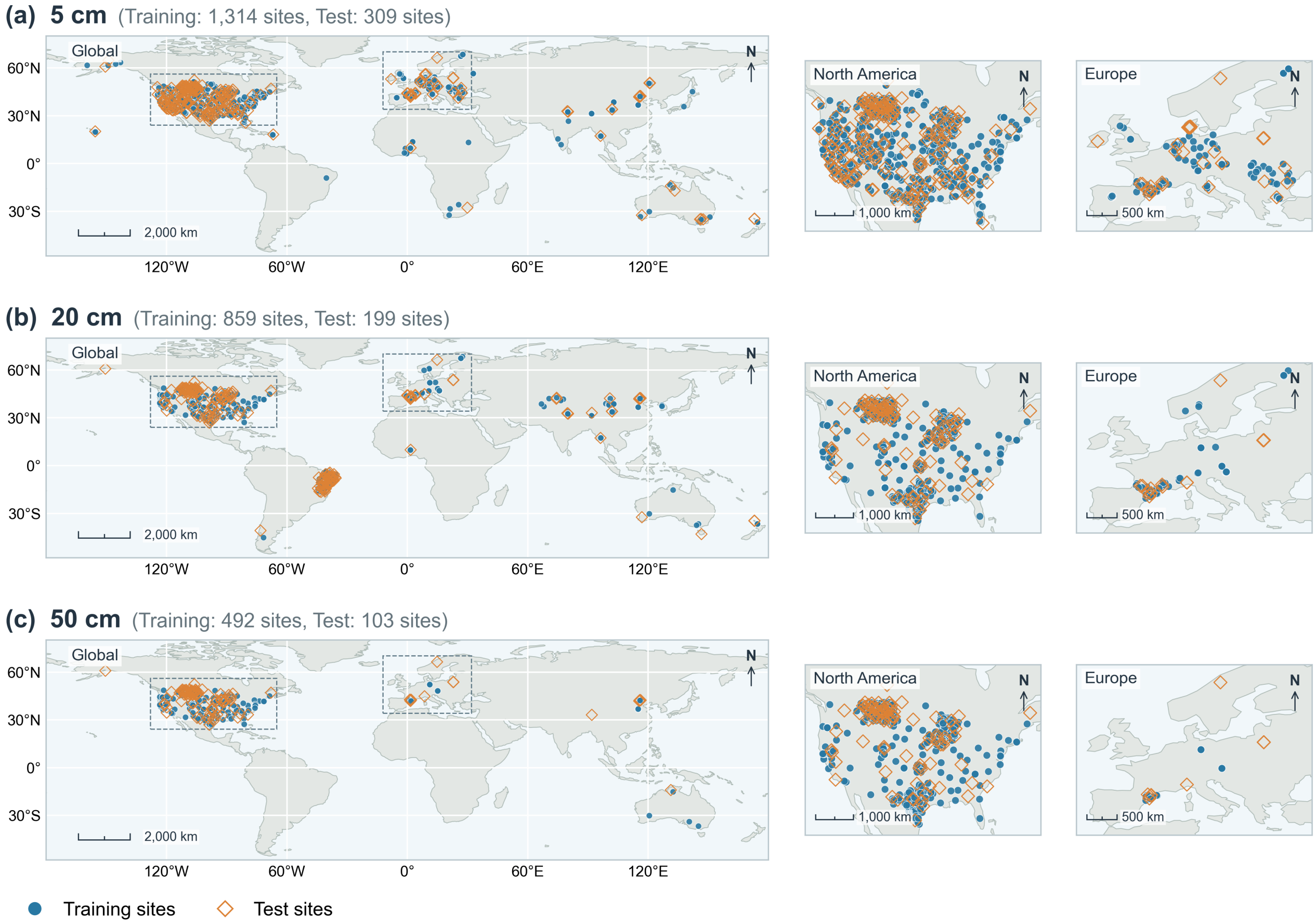

**Fig. 1.** Training and test sites at nominal depths of (a) 5, (b) 20 and (c) 50 cm. Each marker denotes one physical site, and dashed boxes locate the enlargements. Scale bars are exact at their own latitude. Basemap: Natural Earth.

All sources pass the same cleaning steps (Supplementary Text S1). Units are converted to $m^3/m^3$ and time stamps to Coordinated Universal Time (UTC), and sensor depths and station coordinates are checked against the documentation of the provider. Where a source reports several values within an hour, the earliest accepted value is kept; values are neither averaged nor interpolated. Quality flags of the provider are used wherever they exist, including the ISMN flag G [62]. Values outside 0–0.6 $m^3/m^3$ and observations under frozen conditions are removed; frozen conditions are identified by the ISMN flags, by the soil temperature measured at the sensor depth or by the ERA5-Land air and soil temperatures [7]. Series without quality flags for single values pass fixed rules against exact zeros, isolated spikes and runs of identical values. A quality screen applied to most sources removes readings stuck at one value, zero readings in non-arid climates, probes that contradict colocated probes and do not respond to rainfall, and broken segments confirmed against rainfall; differences in moisture level between neighboring stations are not used as a criterion.

## B. Satellite and Environmental Data

Satellite, terrain, soil, climate, land-cover and meteorological inputs are extracted with Google Earth Engine [63], and CCMT, CCMT-WB and the tree baselines share the predictor definitions below; Supplementary Text S2 gives the complete definitions. The SAR group comprises VV, VH, VH − VV and the incidence angle of Sentinel-1 Interferometric Wide swath (IW) Ground Range Detected (GRD) scenes [64]. The optical–thermal group comprises ten Sentinel-2 Level-2A bands, seven Landsat 8/9 Collection 2 Level-2 bands and the Landsat normalized difference vegetation and moisture indices [65], [66]; the Landsat values are sampled at 30-m scale. Both optical sensors are required within ±14 days of the target time, so the optical data are asynchronous observations, not a regular sequence. The timing group holds the acquisition lags of both optical sensors and the sine and cosine of the day of year and, at 5 cm, $\ln(1 + P)$ for the 7-, 30- and 90-day ERA5-Land precipitation totals [7]. Every record has a cut time $c$, the earlier of the measurement time and the Sentinel-1 acquisition time, and the precipitation totals end at $c$. Optical images may follow the target time, so the task is retrospective retrieval, not forecasting.

Static context comprises fifteen numeric inputs and one categorical input: elevation, slope, the sine and cosine of aspect and a slope-only wetness transform $-\ln(\tan \beta + 0.001)$, a proxy inspired by the slope term of the topographic wetness index (TWI) [67], from Copernicus GLO-30 with ALOS AW3D30 gap filling [68], [69]; OpenLandMap clay, sand, soil organic carbon (SOC) and bulk density at the sensor depth [70]; six climate normals from WorldClim [71], the aridity index [72] and TerraClimate [73]; and the WorldCover v200 land-cover class [74]. In total, the tabular predictors of a record comprise 45 numeric inputs at 5 cm (4 SAR, 19 optical–thermal, 7 timing and 15 static), 43 at 20 cm and 44 at 50 cm: the three rainfall totals are removed at 20 and 50 cm, the predicted 5 cm SM is added at 20 cm, and the predicted 5 and 20 cm SM are added at 50 cm (Section III-E). The tree baselines use the same depth-specific tabular predictors (Section IV-A).

Each record also has one Sentinel-1 patch and one Sentinel-2 patch, which CCMT and CCMT-WB encode directly (Section III-C); the tree baselines use 197 fixed image-summary features from the same imagery at every depth. Each patch is cut from the scene matched to the record and has 31 × 31 cells of the nominal 10-m output grid, centered on the site; the grid spacing is $8.98 \times 10^{-5}$° on EPSG:4326, about 10 m north–south and 10 m × cos(latitude) east–west, so a patch spans about 310 m north–south and 240 m east–west at 40° N. The Sentinel-1 patch holds VV and VH in dB and the Sentinel-2 patch the ten Level-2A bands; cells with missing data, defective pixels, clouds, cirrus or cloud shadows are invalid, and snow is marked in a binary channel. The tabular Sentinel values of a record are read from its patches (the mean of the central 3 × 3 Sentinel-1 cells and the central Sentinel-2 cell), so the tabular and the image streams describe the same sample; where the central Sentinel-2 cell is invalid, the nearest cloud-free acquisition within ±14 days supplies the tabular Sentinel-2 values (Supplementary Text S2). The extraction is identical in the training and test sets.

CCMT, CCMT-WB and the tree baselines receive daily precipitation $P$, reference evapotranspiration $ET_0$ and 2-m air temperature $T$ as a sequence of 365 daily steps derived from ERA5-Land [7]; $ET_0$ is calculated with the daily FAO-56 Penman–Monteith equation [75]. All ERA5-Land fields are interpolated bilinearly to the site instead of being read from the 0.1° cell that contains it, so that estimates do not change abruptly at cell boundaries when the model is applied to a map. The sequence consists of the 364 complete UTC days before the day of the cut time c and a last step that covers that day up to c, so no meteorological information from after the cut time enters an estimate. The networks and the tree baselines also receive SMAP Level-4 Version 8 surface (0–5 cm) and root-zone (0–100 cm) SM [76], [77] as 365 daily anomalies aligned with this sequence. Each value is standardized by the mean and standard deviation of the site’s own series over 1 April 2015 to 31 March 2025, so these inputs describe departures from the typical state at the site rather than the SM level of the 9-km product. Incomplete forcing or invalid branch soil inputs set the water-balance residual of CCMT-WB (Section III-G) to zero.

## C. Training and Test Partition

Training and test sites are separated by 10-km site clusters, because random splits overstate mapping accuracy when nearby sites share conditions [78], [79]. Physical sites of all three depths that lie within 10 km of each other are linked, and each set of linked sites forms one cluster (single-linkage clustering), which may extend beyond 10 km. This distance is comparable to the 0.1° grid spacing of the ERA5-Land meteorological inputs. Each cluster belongs as a whole, at every depth, to the test set or to one of five outer folds of the training set, so every test site is at least 10 km from every training site. A randomized, balance-constrained allocation of the clusters limits the test set to 20% of the sites and records at each depth and gives the test set and the folds similar regional coverage and site-mean SM distributions.

Each outer fold is withheld in turn to provide training-set out-of-fold (OOF) predictions. The clusters of the remaining four folds are divided into six parts; each of five paths uses one part for early stopping and fits on the other five. Station-mean OOF errors are correlated within 10 km at 20 cm (5–10 km: $r = 0.52$, 95% interval 0.08–0.77) but not beyond 10 km at 5 or 20 cm (95% intervals include zero; bootstrap over clusters), consistent with a separation set by the error-correlation range [80]. Shallow predictions supplied to deeper models are out-of-fold for training records (Section III-E). No test label enters gradient fitting, preprocessing, early stopping or model selection.

**Table I. Training-Set OOF and Test Cohorts**

| Depth | Training-set OOF records / sites | Test-set records / sites | Total records / sites |
| --- | --- | --- | --- |
| 5 cm | 215,686 / 1,314 | 48,369 / 309 | 264,055 / 1,623 |
| 20 cm | 135,324 / 859 | 29,004 / 199 | 164,328 / 1,058 |
| 50 cm | 74,486 / 492 | 17,226 / 103 | 91,712 / 595 |

Entries are records / physical sites. Sites may occur at several depths.

# III. Methodology

## A. Input Tokenization and Shared Encoder

Each continuous tabular predictor is represented by a piecewise-linear embedding (PLE) [81]. Up to 16 intervals are defined by quantiles of the values in that path’s training records, with duplicate boundaries removed. The embedding gives the fractional position within each interval; the first and last intervals extend linearly beyond the training range. Each dynamic feature embedding is projected to 168 dimensions by a feature-specific linear layer, the Gaussian error linear unit (GELU) [82] and LayerNorm [83]. Image-patch pixels have their own PLE and encoder (Section III-C). Learned feature identities, stream-specific [CLS] tokens and modality embeddings distinguish the SAR, optical–thermal, timing and, at depth, predicted-SM streams:

$$t_{\mathrm{j}} = \varphi_{\mathrm{j}}(PLE_{\mathrm{j}}(x_{\mathrm{j}})) + e_{\mathrm{j}} + e_{\mathrm{m}} \tag{1}$$

Here $\varphi_j$ denotes the learned projection and $e_j$ and $e_m$ identify the feature and modality. The predicted-SM stream holds the predicted 5 cm SM at 20 cm and the predicted 5 and 20 cm SM at 50 cm (Section III-E). The tabular streams, which exclude the static numeric inputs (Section III-D), contain 33 tokens at 5 cm, 32 at 20 cm and 33 at 50 cm, including their stream tokens. Two additional tokens encode the 365-step meteorological sequence and its contextual summaries, and 14 tokens carry the forcing of the last 14 days (Section III-B). Four tokens, two per sensor, represent the Sentinel-1 and Sentinel-2 patches (Section III-C). The encoder therefore receives 53, 52 and 53 tokens at 5, 20 and 50 cm. All tokens pass through a shared pre-normalized encoder with two layers, eight heads of width 21 and feed-forward width 512 [84], [85]. Thus the shared encoder combines feature-level, sequence-level and patch-level representations associated with each retrieval time.

## B. Daily Meteorological Representation

The neural weather encoder transforms daily forcing to $[\ln(1 + P), ET_0/5, T/20]$ and appends the standardized SMAP surface and root-zone anomalies of Section II-B, giving five values per day. Six zero-padding days are prepended to form 53 consecutive seven-day segments. Each segment retains the ordered 35 daily values rather than a weekly mean. A linear layer maps each segment to 64 dimensions. Learned positions and a [CLS] token precede a two-layer Transformer with four heads, feed-forward width 128 and dropout 0.15. Its [CLS] output is projected to a 168-dimensional weather token. The transformed vectors of the last 14 steps also enter the shared encoder as individual daily tokens. Each passes through a linear layer, GELU and LayerNorm to 168 dimensions and receives learned day-position and modality embeddings.

A second 168-dimensional token combines 15 fixed-window summaries—P and $ET_0$ totals and mean T over 7, 30, 90, 180 and 365 days—with surface/target soil attributes and a forcing-validity indicator. Precipitation and $ET_0$ totals are log-transformed, and mean temperature is divided by 20. These meteorological summaries describe antecedent forcing; predicted soil-moisture history is not an input. The tree baselines receive the same forcing, summary, soil and validity inputs in raw tabular form, the SMAP anomaly sequence as 730 daily values with 18 record-level summaries (last-step values, their changes over 1, 3 and 7 days and their 7- to 365-day means), together with image-summary features in place of the image patches (Section IV-A).

## C. Image-Patch Tokens

The patch branch converts the two patches of Section II-B into four encoder tokens, with a separate encoder for each sensor (Fig. 2(b)). The Sentinel-1 encoder reads VV and VH. The Sentinel-2 encoder reads the ten bands, the snow flag and two indices computed per pixel. These are the normalized difference vegetation index, $NDVI = (B8 - B4)/(B8 + B4)$ [86], and the normalized difference moisture index, $NDMI = (B8 - B11)/(B8 + B11)$ [87], both clipped to $[-1, 1]$. They differ from the two tabular Landsat indices of Section II-B, which pair Landsat B5 with B4 and with B6. Each channel except the snow flag receives a PLE with up to 16 intervals. The knots are quantiles of the valid cells among 2,000,000 random draws from the patches of the path’s training records. A per-pixel linear layer maps the encoded channels, plus the raw snow flag for Sentinel-2, to 32 features. GELU follows, and invalid cells are set to zero. Two $3 \times 3$ partial convolutions [88], each followed by GELU, then reduce the grid from $31 \times 31$ to $29 \times 29$ and $27 \times 27$ cells. Each partial convolution divides its weighted window sum by the valid share of the window and keeps an output cell only where at least one input cell is valid. A learned ring embedding is then added to every output cell. The four rings, defined by Chebyshev distance without direction, are the center and the remainders of the $3 \times 3$, $9 \times 9$ and $27 \times 27$ windows.

Each sensor yields two 168-dimensional tokens. The patch token pools the valid output cells by attention with eight heads of width 21. Its query is a linear map of the static-context vector q (Section III-D) concatenated with the center-cell feature taken before convolution. A linear layer and LayerNorm then form the token, and a learned missing token replaces it when the patch has no valid cell. The center token is built from the site’s cell, passed through the same PLE and per-pixel layer before any convolution, so an invalid center is never filled from its neighbors. A linear layer and LayerNorm map this feature to 168 dimensions, and a learned missing token replaces it when the center cell is invalid. Learned embeddings identify the sensor and token type, and the center token also carries a two-state validity embedding. The four image tokens join the encoder input of Section III-A. During training only, each sensor is dropped with probability 0.10 per record, which turns both of its tokens into missing tokens. The two patches of a record also share one randomly chosen training transform: identity, north–south reflection, east–west reflection or 180° rotation. Rotations by 90° and transposes are excluded because the geographic cells are not square. Inference applies neither sensor dropout nor transforms.

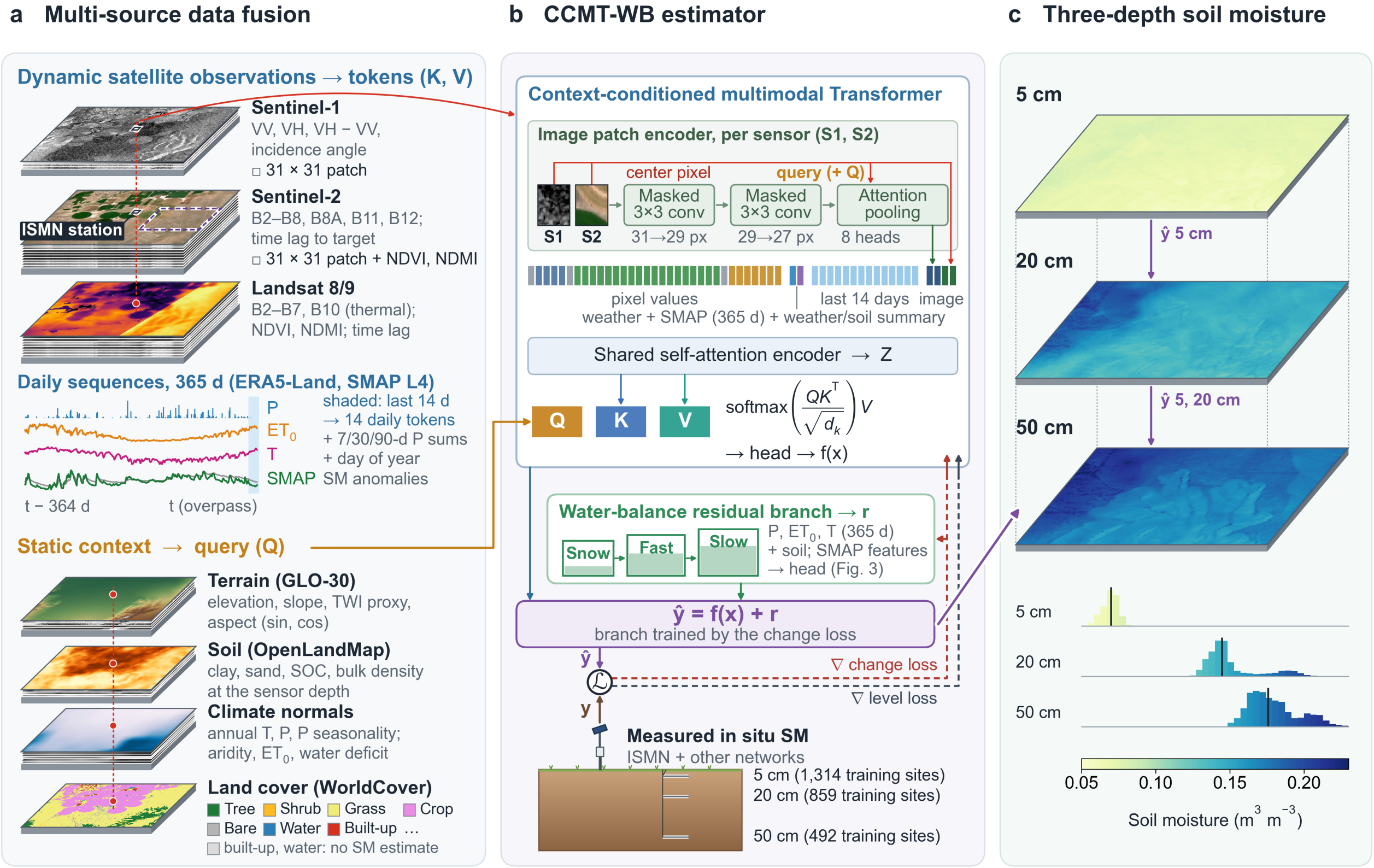

**Fig. 2.** CCMT-WB, illustrated with a 7.0 × 6.4 km scene around the Circleville Soil Climate Analysis Network (SCAN) station (Utah, USA) on 9 June 2024. (a) Inputs, with the 365-step meteorological and SMAP Level-4 anomaly sequences at the station; red dots locate the station pixel, and the outlined 31 × 31-cell patches are encoded directly. The legend lists the land-cover classes present in the scene. (b) Network. The static context supplies query Q, and the encoded tokens supply keys K and values V; the water-balance branch (Fig. 3) adds the residual r to the backbone estimate f(x). Dashed lines show the loss gradients of the second training stage: the change loss updates the backbone and the branch, and the level loss updates the backbone. (c) Estimates at 5, 20 and 50 cm in the 2.6 × 2.5 km window outlined by the dashed line in (a), each averaging 25 models, on one color scale; histograms show the distribution of each map over the window, with the median marked.

## D. Static-Context Fusion

Static numeric predictors use the same training-fitted PLE basis. Their embeddings are concatenated with categorical embeddings of dimension $\min(16, \mathrm{round}(\sqrt{K}) + 1)$, where K includes a reserved unknown category. Dropout, a linear layer, LayerNorm, GELU and a second dropout project the concatenation into a context vector q. Besides entering the patch-pooling queries of Section III-C, this vector queries the shared encoded tokens through multi-head cross-attention:

$$u = q + \text{Drop}[\text{MHA}(q, Z, Z)] \tag{2}$$

where Z holds the encoded tokens, MHA denotes multi-head attention and Drop denotes dropout, so that persistent environment conditions how the dynamic observations are read out. A normalized 168→336→168 feed-forward residual then refines u before a LayerNorm and multilayer perceptron (MLP) head of widths 168→84→42→1 with a linear output; predictions are unconstrained regression values and are not clipped before evaluation. The architecture makes the organization of the measurements explicit. Encoder and static-input dropout are 0.25/0.45, 0.30/0.50 and 0.35/0.55 at 5, 20 and 50 cm. Fig. 2 presents the complete workflow, and Fig. 2(b) summarizes the network, including the water-balance branch of Section III-G.

## E. Surface-to-Depth Cascade

At 20 cm, the input streams include predicted 5 cm SM; at 50 cm they include predicted 5 and 20 cm SM. The shallow predictions come from the CCMT-WB models of the shallower depths and follow standard stacking [35]. The outer-fold assignment of every site is the same at all depths. For a training record, the shallow value is the OOF estimate of the shallower model, that is, the mean of the five path models of the outer fold that withholds the record’s site, so no model supplying that value was fitted on that site. For test records and for mapping, the shallow value is the mean of all 25 shallower models, none of which was fitted on a test site. The 20 cm estimate supplied at 50 cm is produced by the 20 cm CCMT-WB, which received its 5 cm input in the same way. These values are model estimates, not measurements supplied from a probe at the prediction location.

The 5 cm network uses satellite, environmental and meteorological inputs without a predicted-SM history feature. All compared models, including RF and XGBoost, receive the same shallow predictions. Under stacking, the shallower OOF models that supply the training inputs of a deeper model were fitted on sites of that model’s withheld outer fold; the 20 and 50 cm OOF scores are therefore not nested with respect to the shallow stage, whereas the test sites are excluded from fitting at every depth.

Training-set OOF predictions average the five path models of each record’s outer fold, and test predictions average all 25 models (5 outer folds × 5 paths). Every compared method uses this aggregation, and no weights are fitted to combine models.

## F. Preprocessing and Training

For CCMT and CCMT-WB, preprocessing is fitted once per path, only on the records of its training sites, and all training stages of the path share it. It comprises the missing-value means, category vocabularies, standardization, power, robust and quantile transforms of the numeric groups [89], [90] and the patch-channel PLE knots (Section III-C); Supplementary Text S3 lists the transforms and the optimizer settings.

Training has two stages for each outer fold and path. Stage 1 trains the CCMT backbone with group-balanced level loss, change loss and weight averaging, using AdamW [91] with a ten-epoch warm-up and cosine decay of the learning rate [92] for at most 150 epochs. At 5 cm, the backbone starts from random initialization. At 20 and 50 cm, it starts from the selected 5 cm stage-1 backbone of the same outer fold and path: all learned weights that the two models share are copied, and the projections, feature identities, [CLS] token and modality embedding of the predicted-SM stream, which the 5 cm model lacks, are newly initialized. Because every site has the same role at all depths, the OOF and test sites of a deeper model take no part in fitting or stopping this 5 cm backbone. The water-balance branch is added only in stage 2. For $G$ site groups and $n_g$ records in group $g$, the level loss, a mean squared error (MSE) balanced across site groups, is

$$L = \frac{1}{G} \sum_g \frac{1}{n_g} \sum_{i \in g} (\hat{y}_i - y_i)^2 \tag{3}$$

The complete objective adds a change loss, scaled by $\lambda k$, to the level loss in (3). Each pair contains consecutive observations of one station separated by more than zero and at most 14 days, and the change loss is the group-weighted mean squared difference between predicted and observed changes. The factor $k$ is the ratio of weighted label variance to weighted change variance, computed from the path’s training records and pairs. The change-loss coefficient is fixed at $\lambda = 0.3$ at all three depths; in a 5 cm pilot on the stopping sites of two backbone fits, it gave both the lowest root-mean-square error (RMSE) and the highest change correlation among $\lambda = 0$, 0.1 and 0.3 (Supplementary Text S3), and it is not reselected using the OOF or test results.

Each site group contributes equal total weight, and records within a group have equal weight. A site group is a single site or, in a few cases, two to seven nearby sites, such as the seven profiles at Hohes Holz; the 10-km clusters define the site roles (Section II-C) but not the weights, and at 5 cm the training set has 1,303 site groups in 847 clusters. Early stopping monitors the group-balanced level RMSE on the stopping sites, and the retained state is either the best epoch or an average of end-of-epoch weights [93] over a window ending at the last trained epoch, whichever has the lower stopping-site RMSE.

Stage 2 initializes CCMT-WB with the selected stage-1 backbone and a freshly initialized water-balance branch using the path’s fixed seed. The residual output layer has zero weights and bias, making the initial prediction equal to the trained backbone. Backbone and branch are then updated jointly with a fresh optimizer, the restarted learning-rate schedule and the same early-stopping and weight-averaging rules. In this stage the level loss updates the backbone only, and the water-balance branch is trained by the change loss only: the branch learns from how SM changes between successive observations at a station, which a storage recurrence driven by precipitation and evaporative demand can explain, while the level of the estimate remains the task of the backbone. The deployed estimator is this single network; equal-weight averaging applies only across its path models.

## G. Differentiable Water-Balance Branch

CCMT denotes the context-conditioned multimodal Transformer of Sections III-A–III-D, including its image-patch tokens. CCMT-WB adds an open-loop daily water-balance branch whose residual is added to the output of its CCMT backbone within the same network. Let $S$, $F$ and $L$ denote snow, fast storage and slow storage in millimeters. Precipitation is partitioned into rain $R$ and snowfall using a rain fraction that increases linearly from zero at 0 °C to one at 2 °C. Snowmelt follows a temperature-index formulation [94]; melt $M$ is limited by snow availability, with the degree-day factor fixed here at 3 mm $°C^{-1}$ $day^{-1}$. Fig. 3 shows one daily step. Daily storage updates are

$$\begin{gathered} S_{t+1} = S_t + P_t - R_t - M_t \\ F_{t+1} = F_t + R_t + M_t - Q_{f,t} - E_{f,t} - D_{f,t} \\ L_{t+1} = L_t + D_{f,t} - Q_{s,t} - E_{s,t} - D_{s,t} \end{gathered} \tag{4}$$

where $Q$ denotes capacity overflow, $E$ evapotranspiration and $D$ nonlinear drainage; fast-store drainage enters the slow store. For each store the update applies capacity overflow first, evapotranspiration second and drainage last. Evapotranspiration is limited by available storage and the store’s share of scaled $ET_0$. Drainage is the available-water-limited product of its recession coefficient, capacity and remaining storage fraction raised to a learned exponent. Snow starts at zero and both liquid stores start at half capacity. These transitions conserve water within the conceptual stores; the capacities represent effective storage, with depth expressed through soil covariates rather than geometric layer thickness.

A soil MLP with 24 hidden units and tanh activation produces eight sigmoid-bounded parameters. Fast and slow capacities span 15–75 and 30–150 mm. Both recession coefficients span 0.001–0.5 $day^{-1}$, both exponents span 1–8, the $ET_0$ multiplier spans 0.2–1.5 and its fast-store fraction spans 0.1–0.9. The 5 cm branch uses the four surface soil attributes, and the deeper branches use these plus the corresponding target-layer attributes. A learned affine mapping of final fast-store saturation has lower and upper endpoints constrained to 0–0.12 and 0.25–0.65 $m^3/m^3$. This mapping is a feature readout, not a conversion based on measured layer thickness. Because the output layer of the soil MLP starts with zero weights, the eight parameters begin stage 2 at the same values at every site (45 and 90 mm, 0.02 and 0.01 $day^{-1}$, exponents of 3, an $ET_0$ multiplier of 1 and a fast-store fraction of 0.5), and the two endpoints begin at 0.02 and 0.50 $m^3/m^3$; the hidden layer is initialized with the path’s fixed seed, and all are then optimized jointly with the backbone. After training, the fast and slow capacities at the station of Fig. 3 are 44 and 88 mm (means of the 25 models).

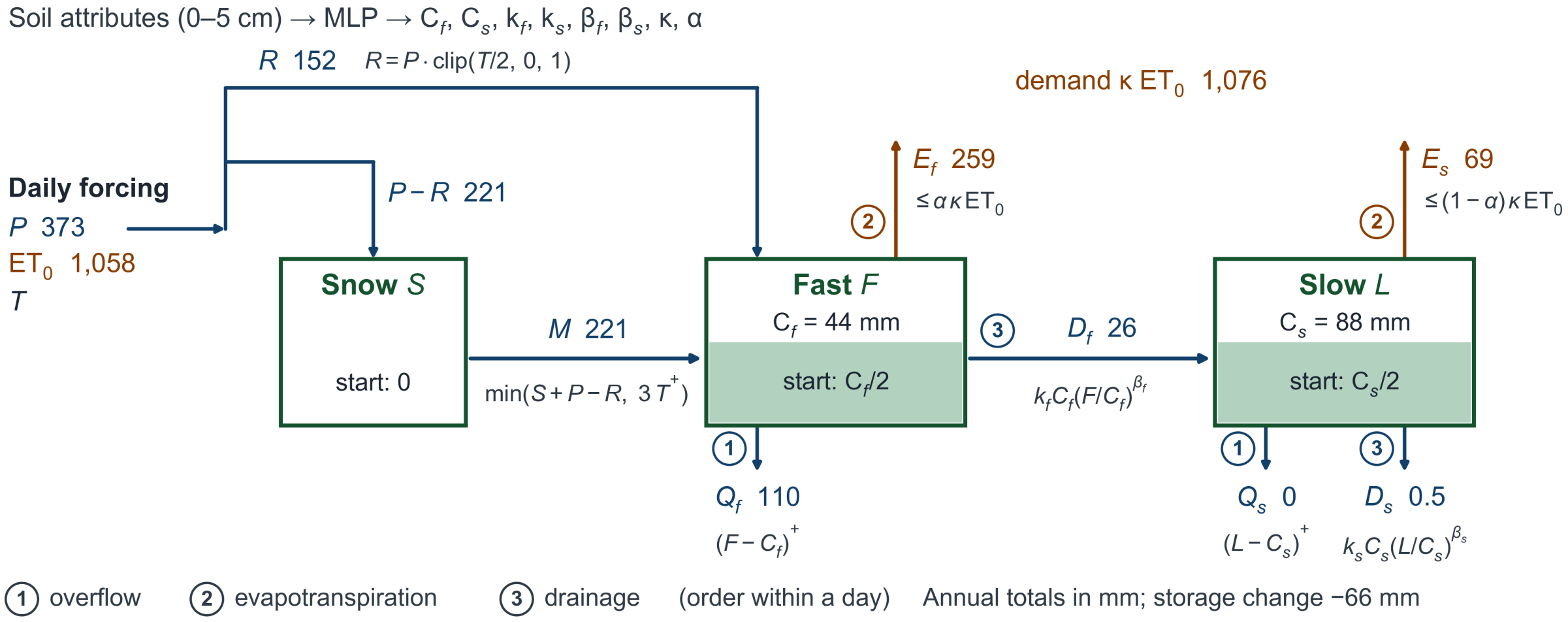

**Fig. 3.** One daily step of the water-balance branch of (4), shown for the 5 cm CCMT-WB at the station pixel of Fig. 2 over the 365 forcing steps ending at 13:00 UTC on 9 June 2024. Circled numbers give the order of the losses of each liquid store within a day; $\alpha$ and $1 - \alpha$ are the shares of the scaled reference evapotranspiration $\kappa ET_0$ taken from the fast and slow stores, and $T^+ = \max(T, 0)$. Shading marks the initial storage. Numbers are totals over the 365 steps in mm, averaged over the 25 models and rounded independently; $C_f$ and $C_s$ are the capacities after training. The stores lose 66 mm over the period because both liquid stores start half full and end empty.

The branch yields four process features $z = (z_1, z_2, z_3, z_4)$ from the stores after the last of the 365 daily steps, denoted $S_e$, $F_e$ and $L_e$:

$$
\begin{gathered}
z_1 = \theta_{\mathrm{lo}} + (\theta_{\mathrm{hi}} - \theta_{\mathrm{lo}}) F_e / C_f \\
z_2 = L_e / C_s, \quad z_3 = \ln(1 + S_e) / \ln 101 \\
z_4 = \overline{L}_{30} / C_s \\
g(z, s) = w^T \tanh(W[z; s] + b) + c
\end{gathered}
\tag{5}
$$

where $\theta_{\mathrm{lo}}$ and $\theta_{\mathrm{hi}}$ are the learned endpoints of the fast-store mapping and $\bar{L}_{30}$ is the mean of $L$ over the final 30 days; dividing by ln 101 scales a snow store of 100 mm to one. The four features are the mapped final fast state, the final slow saturation, the log-transformed snow storage and the mean slow saturation over the final 30 days. The head $g$, with one hidden layer of 16 tanh units, maps $z$ and eight SMAP features $s$ of the record, the last-step surface and root-zone anomalies and their changes over 1, 3 and 7 days, to the residual $r = g(z, s)$ added to the backbone output; the storage recurrence itself receives only $P$, $ET_0$ and $T$. Its hidden layer $(W, b)$ is freshly initialized using the path’s fixed seed, and its output weights $w$ and bias $c$ start at zero. In the second training stage the change loss updates the soil MLP, the bounded readout endpoints and the residual head through the daily recurrence, jointly with the backbone. The recurrence is open-loop, with no predicted-history input or state nudging. For example, at the station of Fig. 2 on 9 June 2024 all three stores are empty after the recurrence, so $z = (\theta_{lo}, 0, 0, 0)$, and $r$ varies only with the SMAP features; at the station the 25 models give $r$ between $-0.020$ and $+0.012$ $m^3/m^3$ (mean $-0.007$ $m^3/m^3$). With inputs $x$, the backbone estimate $f(x)$ and the branch residual give the CCMT-WB prediction

$$\hat{y} = f(x) + g(z, s) \tag{6}$$

CCMT-WB is used directly as one network at all three depths, as shown in Fig. 2(b). Its path models are averaged with equal weights as described in Section III-E.

# IV. Experimental Design

## A. Baselines

RF [95] and XGBoost [96] use the same record alignment and site roles as the neural models. All receive tabular numeric and categorical predictors, the ordered 365 × 3 meteorological sequence, the 365 × 2 SMAP anomaly sequence, fixed-window summaries, soil attributes, validity indicators and the shallow estimates appropriate to depth. RF and XGBoost additionally receive 197 fixed image-summary features from the same satellite imagery at every depth; CCMT-WB learns directly from image patches. Numeric imputation and categorical encoding are fitted within each training path. All methods use equal aggregate weight per site group. Table II records the configurations. All forests are fitted with 100 trees.

**Table II. Model Configurations**

| Model | Representation and objective | Fitting configuration |
| --- | --- | --- |
| CCMT | PLE tabular tokens, 365-day weather token with SMAP anomalies, summary token, 14 daily tokens and four image tokens from 31 × 31 Sentinel-1/2 patches; static-context query; group-balanced level MSE and change loss ($\lambda = 0.3$) | Two-layer shared encoder; width 168; ≤150 epochs; stopping patience 20; best checkpoint or averaged weights |
| CCMT-WB (proposed) | CCMT plus a differentiable water-balance residual in one network, as in (6); group-balanced level MSE on the backbone and change loss ($\lambda = 0.3$) on backbone and branch | Initialized from the selected CCMT with a freshly initialized water-balance branch and a zeroed residual output layer; ≤150 epochs; stopping patience 20; best checkpoint or averaged weights |
| Training-matched CCMT (control) | CCMT-WB with the residual of the water-balance branch held at zero, so that the estimate is that of the backbone; group-balanced level MSE and change loss ($\lambda = 0.3$) on the backbone | Second training stage of CCMT-WB repeated from the same selected CCMT, with the same seeds, inputs and settings; ≤150 epochs; stopping patience 20; best checkpoint or averaged weights |
| Random Forest | Tabular predictors, 365 × 3 forcing, 365 × 2 SMAP anomalies, window summaries, soil and shallow inputs; 197 image-summary features; squared-error splits and group weights | 100 trees per path; minimum leaf 5; feature fraction 0.5; bootstrap |
| XGBoost | Same inputs as Random Forest; group-weighted squared error | Depth 8; rate 0.05; row/column fraction 0.8; minimum child weight 5; ≤3,000 rounds; stopping patience 100 |

Tree inputs include image-summary features at every depth; the neural models encode patches directly. Neural training is described in Section III-F and the comparisons in Section IV-B. The training-matched CCMT is the control for the water-balance branch (Section IV-B).

## B. Comparisons and Model Aggregation

Each depth uses five outer folds and five paths per fold. OOF predictions average the five paths that exclude the evaluated outer fold; test predictions average all 25 path models. The same aggregation and record alignment are used for all methods. Tree hyperparameters are fixed, and XGBoost uses only the stopping sites to select the number of boosting rounds.

The primary comparison evaluates the complete CCMT-WB method against RF and XGBoost. CCMT-WB is also compared with CCMT, its backbone without the water-balance branch. The backbone already encodes the same 365-day meteorological sequence with a Transformer (Section III-B), so the two models have access to the same forcing, and their difference does not reflect additional meteorological input. Every CCMT model stops by the early-stopping rule well before the 150-epoch limit, and CCMT-WB starts from that state with a zero residual. Because the second stage also continues the training of the backbone, a further control, the training-matched CCMT, repeats the second stage without the branch, with the same initial state, seeds and settings; the difference between CCMT-WB and the training-matched CCMT isolates the branch. The change-loss coefficient is fixed at $\lambda = 0.3$ for both (Section III-F). A further comparison at 5 cm assesses the image patches: both training stages are repeated with the same data, site roles, seeds and settings but without the four image tokens, while the tabular Sentinel-1 and Sentinel-2 values at the station cell are retained. Two further evaluations use the test records: a split of the test sites by spatial blocks and a comparison with existing SM products (Section V-E).

## C. Evaluation Metrics

The primary outcomes are record-pooled RMSE in $m^3/m^3$ and $R^2 = 1 - SSE/SST$, where SSE is the sum of squared errors and SST the total sum of squares about the mean observation of the evaluated cohort; all methods are evaluated on identical records at each depth. Mean bias and the unbiased RMSE, $ubRMSE = \sqrt{(RMSE^2 - bias^2)}$, distinguish the mean offset from the remaining error [23]. The within-station correlation is the Pearson correlation between estimates and observations after the mean of each station is removed from both, and the within-station RMSE is the RMSE after the mean error of each station is removed from the errors of its records; both measure agreement with the temporal variation at a station. The change correlation and the change RMSE are the Pearson correlation and the RMSE between estimated and observed changes over consecutive observations at the same station no more than 14 days apart. Dry-end and wet-end RMSE are computed over records whose observations are at or below the 10th percentile and at or above the 90th percentile of the training-set OOF observations of that depth; the same thresholds are reused on the test set. For the comparisons in Section V-C, sites are divided into dry, intermediate and wet sites by thirds of site-mean observed SM, with limits fixed from the training sites, and into Köppen–Geiger climate groups [97]; a climate group is examined when it has at least ten sites in both cohorts. Differences between methods are tested separately on the OOF and on the test records with a paired site bootstrap [98] of 4,000 resamples that retains all records of each sampled site; a difference is called significant when its 95% percentile interval excludes zero. Supplementary Text S4 defines the further diagnostics reported in the Supplementary Material.

# V. Results

## A. Accuracy at Three Depths

Table III summarizes OOF and test accuracy at the three depths. At 5 cm, the OOF cohort contains 215,686 records from 1,314 sites and the test cohort contains 48,369 records from 309 sites. CCMT-WB attains OOF RMSE = 0.0738 $m^3/m^3$ and $R^2 = 0.5310$, and test RMSE = 0.0784 $m^3/m^3$ and $R^2 = 0.4604$. At 20 and 50 cm, its test RMSEs are 0.0829 and 0.0976 $m^3/m^3$, with $R^2$ of 0.3891 and 0.1951; its OOF RMSEs are 0.0856 and 0.0933 $m^3/m^3$, with $R^2$ of 0.4086 and 0.3445. Depth cohorts differ in site composition and sample size.

**Table III. OOF and Test Accuracy on Identical Records Within Each Depth**

| Depth (cm) | Model | RMSE | ubRMSE | Bias | $R^2$ | Within-station r | Change r |
| --- | --- | --- | --- | --- | --- | --- | --- |
| **Training-set OOF records** | | | | | | | |
| 5 | CCMT | 0.0743 | 0.0741 | +0.0054 | 0.5237 | 0.7327 | 0.6698 |
| | **CCMT-WB** | **0.0738** | **0.0737** | **+0.0041** | **0.5310** | **0.7379** | **0.6778** |
| | Random Forest (100 trees) | 0.0745 | 0.0744 | +0.0030 | 0.5221 | 0.7386 | 0.6512 |
| | XGBoost | 0.0737 | 0.0735 | +0.0047 | 0.5321 | 0.7412 | 0.6592 |
| 20 | CCMT | 0.0861 | 0.0857 | −0.0084 | 0.4011 | 0.6783 | 0.5450 |
| | **CCMT-WB** | **0.0856** | **0.0848** | **−0.0117** | **0.4086** | **0.6806** | **0.5475** |
| | Random Forest (100 trees) | 0.0832 | 0.0832 | −0.0015 | 0.4406 | 0.6780 | 0.5051 |
| | XGBoost | 0.0833 | 0.0832 | −0.0032 | 0.4397 | 0.6773 | 0.5039 |
| 50 | CCMT | 0.0942 | 0.0941 | +0.0031 | 0.3317 | 0.6113 | 0.4542 |
| | **CCMT-WB** | **0.0933** | **0.0933** | **+0.0002** | **0.3445** | **0.6154** | **0.4507** |
| | Random Forest (100 trees) | 0.0943 | 0.0941 | +0.0070 | 0.3295 | 0.5981 | 0.3974 |
| | XGBoost | 0.0933 | 0.0930 | +0.0064 | 0.3448 | 0.6005 | 0.3923 |
| **Test records** | | | | | | | |
| 5 | CCMT | 0.0787 | 0.0784 | +0.0066 | 0.4567 | 0.7460 | 0.6657 |
| | **CCMT-WB** | **0.0784** | **0.0783** | **+0.0045** | **0.4604** | **0.7525** | **0.6756** |
| | Random Forest (100 trees) | 0.0788 | 0.0788 | +0.0036 | 0.4550 | 0.7546 | 0.6485 |
| | XGBoost | 0.0793 | 0.0792 | +0.0046 | 0.4482 | 0.7585 | 0.6652 |
| 20 | CCMT | 0.0840 | 0.0826 | +0.0152 | 0.3737 | 0.7175 | 0.5968 |
| | **CCMT-WB** | **0.0829** | **0.0816** | **+0.0147** | **0.3891** | **0.7231** | **0.6039** |
| | Random Forest (100 trees) | 0.0869 | 0.0846 | +0.0199 | 0.3288 | 0.7308 | 0.5675 |
| | XGBoost | 0.0857 | 0.0839 | +0.0175 | 0.3479 | 0.7321 | 0.5746 |
| 50 | CCMT | 0.0981 | 0.0970 | +0.0143 | 0.1868 | 0.6497 | 0.4871 |
| | **CCMT-WB** | **0.0976** | **0.0966** | **+0.0133** | **0.1951** | **0.6566** | **0.4917** |
| | Random Forest (100 trees) | 0.1004 | 0.0975 | +0.0238 | 0.1477 | 0.6441 | 0.4645 |
| | XGBoost | 0.1003 | 0.0971 | +0.0251 | 0.1495 | 0.6414 | 0.4522 |

RMSE, ubRMSE and bias are in $m^3/m^3$; bias is the mean of the estimates minus the observations. Bold rows identify CCMT-WB; CCMT is its backbone without the water-balance branch. Random Forest and XGBoost use 197 image-summary features at every depth. The test sets are those of Fig. 1. OOF estimates average the five path models trained without the site; test estimates average all 25 models. ubRMSE, bias, within-station r and change r are defined in Section IV-C.

On the 5 cm OOF records, RF and XGBoost attain RMSEs of 0.0745 and 0.0737 $m^3/m^3$, with $R^2$ of 0.5221 and 0.5321, respectively, against 0.0738 $m^3/m^3$ for CCMT-WB; the differences of CCMT-WB from RF and XGBoost are −0.0007 $m^3/m^3$ [−0.0017, +0.0003] and +0.0001 $m^3/m^3$ [−0.0010, +0.0012], with 95% intervals from the paired site bootstrap. On the 5 cm test records, RF and XGBoost attain RMSEs of 0.0788 and 0.0793 $m^3/m^3$; CCMT-WB is lower by 0.0004 and 0.0009 $m^3/m^3$, and both intervals include zero. At 5 cm, the RMSE differences between CCMT-WB and the two tree baselines are therefore not significant on either record set. At 20 cm, the test RMSEs are 0.0829, 0.0869 and 0.0857 $m^3/m^3$ for CCMT-WB, RF and XGBoost; CCMT-WB is significantly more accurate than RF (−0.0040 $m^3/m^3$ [−0.0071, −0.0009]), and its difference from XGBoost is −0.0028 $m^3/m^3$ [−0.0054, +0.0001]. On the 20 cm OOF records the order is reversed, with 0.0832 and 0.0833 $m^3/m^3$ for RF and XGBoost against 0.0856 $m^3/m^3$, and both intervals include zero. At 50 cm, the test RMSEs are 0.0976, 0.1004 and 0.1003 $m^3/m^3$, and both differences include zero. CCMT-WB has the lowest test RMSE of the four methods at every depth (Fig. 4). At 5 cm, CCMT-WB has the highest change correlation on both OOF and test records (0.6778 and 0.6756), and its change RMSE is lower than that of RF by 3.1% and 3.4% and lower than that of XGBoost by 2.0% and 1.1% on the two record sets, with 95% intervals that exclude zero. At 20 cm it also has the highest change correlation on both record sets (test: 0.6039), and its change RMSE is lower than that of both tree baselines by 2.6% to 3.4%, with intervals that exclude zero. At 50 cm its change RMSE is lower than that of XGBoost on both record sets (by 2.7% and 2.3%); the change correlation is highest for CCMT on the OOF records (0.4542 against 0.4507) and for CCMT-WB on the test set (0.4917). Within-station correlation at 5 cm is highest for XGBoost on both record sets (test: 0.7585, against 0.7525 for CCMT-WB). At 20 cm it is highest for XGBoost on the test set (0.7321) and for CCMT-WB on the OOF records (0.6806); at 50 cm CCMT-WB is highest on both record sets (test: 0.6566).

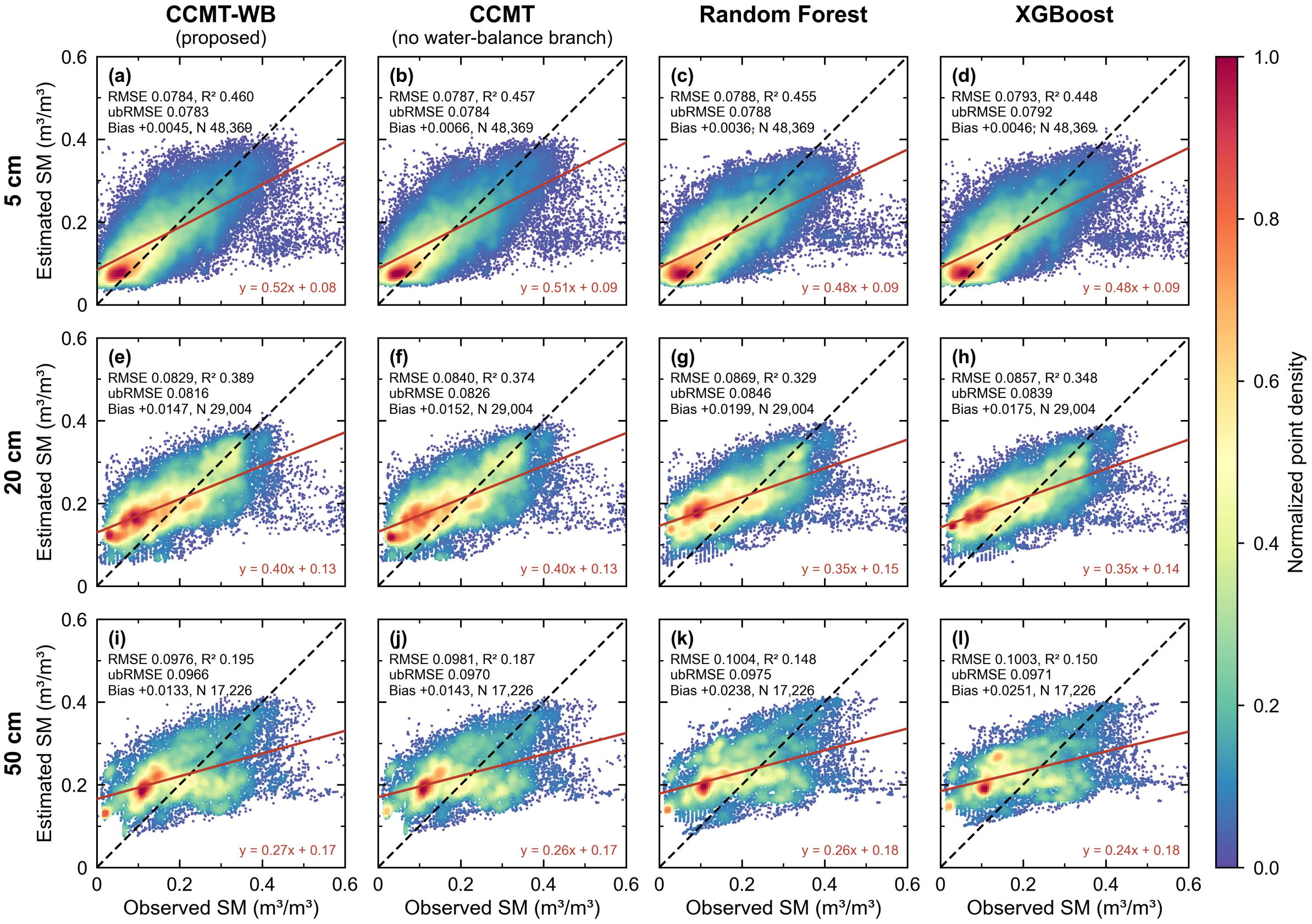

**Fig. 4.** Estimated versus observed SM on the test sets of Table I at 5, 20 and 50 cm (rows) for the four methods (columns). Point color gives the local point density normalized within each panel; the dashed line is 1:1 and the red line is the least-squares fit. RMSE, ubRMSE and bias are in $m^3/m^3$.

Table IV reports the RMSE at the dry and wet ends of the observed range; Supplementary Table S1 adds ubRMSE and bias. CCMT-WB has the lowest dry-end RMSE of the four methods at every depth on both the OOF and the test records (test: 0.0735, 0.0998 and 0.1353 $m^3/m^3$ at 5, 20 and 50 cm). At the wet end, CCMT-WB is lowest on the 5 cm OOF records (0.1206 $m^3/m^3$) and on the 20 cm test records (0.2015 $m^3/m^3$), CCMT is lowest on the 5 cm test records (0.1560 $m^3/m^3$) and XGBoost on the 50 cm test records (0.1814 $m^3/m^3$). On the OOF records at 20 and 50 cm, RF has the lowest wet-end RMSE (0.1316 and 0.1423 $m^3/m^3$).

**Table IV. RMSE at the Dry and Wet Ends of the Observed Range**

| Depth (cm) | Model | Training-set OOF records | | Test records | |
| --- | --- | --- | --- | --- | --- |
| | | **Dry end** | **Wet end** | **Dry end** | **Wet end** |
| 5 | CCMT | 0.0803 | 0.1214 | 0.0755 | 0.1560 |
| | **CCMT-WB** | **0.0789** | **0.1206** | **0.0735** | **0.1578** |
| | RF | 0.0846 | 0.1271 | 0.0776 | 0.1640 |
| | XGBoost | 0.0841 | 0.1218 | 0.0779 | 0.1640 |
| 20 | CCMT | 0.1028 | 0.1422 | 0.1008 | 0.2021 |
| | **CCMT-WB** | **0.1003** | **0.1421** | **0.0998** | **0.2015** |
| | RF | 0.1076 | 0.1316 | 0.1110 | 0.2101 |
| | XGBoost | 0.1059 | 0.1336 | 0.1074 | 0.2101 |
| 50 | CCMT | 0.1301 | 0.1442 | 0.1375 | 0.1870 |
| | **CCMT-WB** | **0.1234** | **0.1457** | **0.1353** | **0.1847** |
| | RF | 0.1343 | 0.1423 | 0.1408 | 0.1843 |
| | XGBoost | 0.1342 | 0.1441 | 0.1457 | 0.1814 |

RMSE in $m^3/m^3$ on the records of Table III. The dry end comprises records with observations at or below the 10th percentile, and the wet end those at or above the 90th percentile, of the training-set OOF observations of each depth (0.043 and 0.328, 0.080 and 0.386, and 0.077 and 0.394 $m^3/m^3$ at 5, 20 and 50 cm). Supplementary Table S1 adds ubRMSE and bias. RF, random forest (100 trees). Bold rows identify CCMT-WB.

## B. Contributions of the Water-Balance Branch and the Image Patches

CCMT-WB is first compared with CCMT, its backbone before the second training stage (Section IV-B); this difference is the combined effect of the second training stage and the water-balance branch. At 5 cm, CCMT-WB changes the RMSE relative to CCMT by $-0.0006$ $m^3/m^3$ on the OOF records (95% interval $[-0.0012, +0.0001]$) and by $-0.0003$ $m^3/m^3$ on the test records ($[-0.0010, +0.0004]$); neither difference is significant. Its change RMSE is lower by 0.8% and 1.1% on the two record sets, with intervals that exclude zero, and the change correlation rises from 0.6698 to 0.6778 and from 0.6657 to 0.6756. At 20 and 50 cm, CCMT-WB lowers the RMSE relative to CCMT by 0.0005 and 0.0009 $m^3/m^3$ on the OOF records and by 0.0010 and 0.0005 $m^3/m^3$ on the test records (Table III); none of these differences is significant. Its change RMSE is lower at 20 cm on the test records (by 0.6%) and higher at 50 cm on the OOF records (by 1.1%), with intervals that exclude zero, and does not differ significantly in the other two cases. Section V-C shows these differences at dry, intermediate and wet sites.

The contribution of the branch is assessed against the training-matched CCMT, which starts from the same stage-1 model and receives the same second training stage. At 50 cm, the branch lowers the within-station RMSE on the test records from 0.0483 to 0.0479 $m^3/m^3$ (difference $-0.0004$ $m^3/m^3$, 95% interval $[-0.0006, -0.0001]$), with a change in the same direction on the OOF records ($-0.0002$ $m^3/m^3$ $[-0.0004, +0.0000]$); the pooled RMSE does not differ significantly (0.0976 $m^3/m^3$ for CCMT-WB against 0.0972 $m^3/m^3$ for the training-matched CCMT on the test records), because differences in the station-mean level offset this gain. At 20 cm, the branch lowers the pooled test RMSE from 0.0834 to 0.0829 $m^3/m^3$ ($-0.0005$ $m^3/m^3$ $[-0.0009, -0.0001]$) and reduces the wet bias from 0.0158 to 0.0147 $m^3/m^3$, whereas the OOF RMSE is higher by 0.0006 $m^3/m^3$ ($[+0.0002, +0.0010]$), so this benefit depends on the set of stations. At 5 cm, neither the pooled nor the within-station RMSE differs significantly on either record set.

In a check of ten 5 cm models (two paths in each of the five outer folds), the storage recurrence satisfied the water budget and the capacity constraints. The wetness simulated by the stores alone had a within-station correlation of 0.63 with the observed SM at stations not used in training, and of 0.56 with the observed changes. The branch output also reads the SMAP anomalies and is more sensitive to their temporal variation than to the state of the stores, so the differences above measure the branch as a whole and cannot be attributed to the storage recurrence alone.

The contribution of the image patches is evaluated at 5 cm against CCMT-WB trained without the four image tokens (Section IV-B). Because both models receive the tabular Sentinel values at the station cell, the comparison measures what the imagery around the station adds to the values at the station cell. The results support retaining the patches. Their clearest contribution is to the temporal variation at a station and to the estimates under wet conditions, and both appear on the OOF records and on the test set. With the patches, the within-station correlation is 0.738 against 0.733 on the OOF records (difference +0.0050 [+0.0033, +0.0069]) and 0.753 against 0.748 on the test set (+0.0044 [+0.0024, +0.0065]), and the change correlation is 0.678 against 0.672 (+0.0058 [+0.0040, +0.0077]) and 0.676 against 0.672 (+0.0035 [+0.0008, +0.0063]). These gains are small, but all four intervals lie above zero. The wet-end RMSE is lower with the patches by 0.0028 $m^3/m^3$ on the OOF records (0.1206 against 0.1234 $m^3/m^3$; [−0.0038, −0.0018]) and by 0.0017 $m^3/m^3$ on the test set (0.1578 against 0.1596 $m^3/m^3$; [−0.0026, −0.0010]). $R^2$ is higher with the patches on both sets (0.5310 against 0.5293 on the OOF records and 0.4604 against 0.4594 on the test set), and the RMSE and ubRMSE are lower by 0.0001 to 0.0002 $m^3/m^3$ (OOF: RMSE 0.0738 against 0.0739 $m^3/m^3$ and ubRMSE 0.0737 against 0.0738 $m^3/m^3$; test: 0.0784 against 0.0785 $m^3/m^3$ and 0.0783 against 0.0784 $m^3/m^3$); the intervals of these pooled differences include zero (RMSE −0.0001 $m^3/m^3$ [−0.0006, +0.0003] on the OOF records and −0.0001 $m^3/m^3$ [−0.0005, +0.0004] on the test set). The patches therefore improve the tracking of wetting and drying at a station and the wet-end estimates, whereas the evidence does not establish an improvement of the pooled RMSE at 5 cm. The mean bias is slightly larger with the patches (+0.0041 against +0.0030 $m^3/m^3$ on the OOF records and +0.0045 against +0.0039 $m^3/m^3$ on the test set), and the dry-end RMSE does not differ. The trained model also depends on the patches: when each record is given the patches of another record, the OOF RMSE of CCMT-WB rises from 0.0738 to 0.0747 $m^3/m^3$ (+0.0009 $m^3/m^3$ [+0.0007, +0.0012]).

## C. Site Conditions Favoring Each Method

The dry, intermediate and wet sites and the Köppen–Geiger climate groups are defined in Section IV-C. Fig. 5 shows the RMSE of the four methods at dry, intermediate and wet sites on both site sets. At dry sites, whose mean observed SM lies in the lowest third of the training sites (at most 0.135, 0.131 and 0.183 $m^3/m^3$ at 5, 20 and 50 cm), CCMT-WB is significantly more accurate than other methods at 5 and 50 cm. At 5 cm, it is more accurate than RF and XGBoost on the training-set OOF sites (by 0.0025 and 0.0028 $m^3/m^3$) and than CCMT on the test sites (by 0.0016 $m^3/m^3$). At 50 cm, it is more accurate than RF and XGBoost on the test sites (0.0996 against 0.1093 and 0.1105 $m^3/m^3$) and than CCMT on the OOF sites (by 0.0041 $m^3/m^3$). At the 20 cm dry test sites, CCMT-WB has a lower RMSE than RF at 45 of the 66 sites, but the difference in pooled RMSE (−0.0081 $m^3/m^3$ [−0.0164, +0.0009]) is not significant. This pooled difference is determined mainly by a few sites with long records: the ten sites with the most records contribute 73% of the records of these dry sites.

At wet sites, whose mean observed SM lies in the highest third of the training sites (above 0.215, 0.238 and 0.294 $m^3/m^3$), the two site sets differ at 20 cm. On the training-set OOF sites, RF and XGBoost are significantly more accurate than CCMT-WB (by 0.0074 and 0.0063 $m^3/m^3$). On the test sites the order is reversed, and CCMT-WB is significantly more accurate than both tree baselines (0.0972 against 0.1008 and 0.1009 $m^3/m^3$). The OOF sites are excluded only from the five path models that predict them and are used in fitting the models of the other folds, whereas the test sites are withheld from all training, early stopping and model selection. On the test sites, which no model has seen, CCMT-WB is significantly more accurate than both tree baselines at the wet sites at 20 cm and at the dry sites at 50 cm, and more accurate than XGBoost at the wet sites at 5 cm (0.1138 against 0.1181 $m^3/m^3$). At intermediate sites, RF and XGBoost are significantly more accurate than CCMT-WB on the 5 cm OOF sites (by 0.0020 $m^3/m^3$), and CCMT-WB is significantly more accurate than CCMT on the 5 cm OOF sites and the 20 cm test sites.

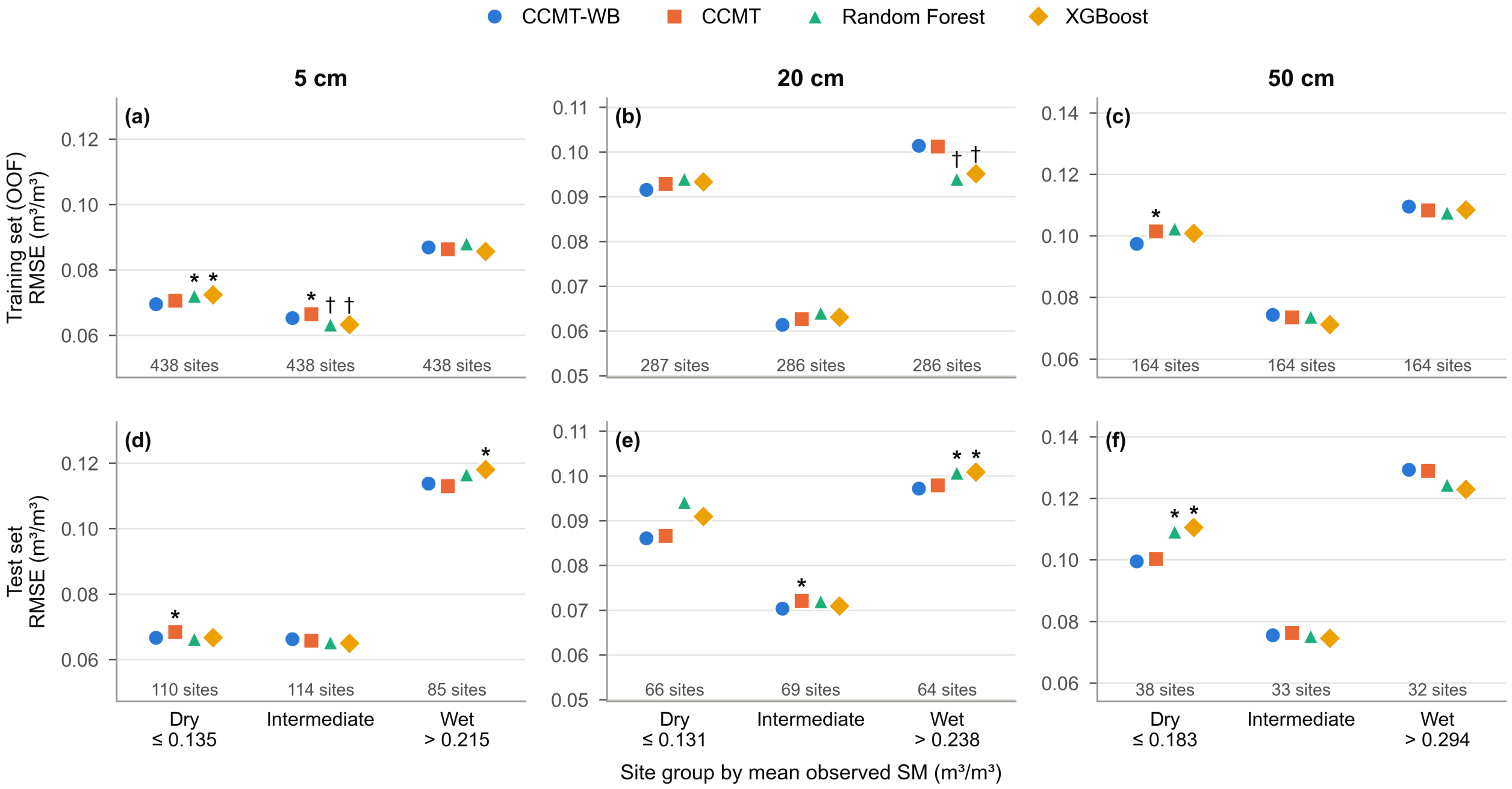

**Fig. 5.** RMSE of the four methods at dry, intermediate and wet sites (thirds of site-mean observed SM; limits in $m^3/m^3$) on (a)–(c) the training-set OOF records and (d)–(f) the test records, with the number of dry, intermediate and wet sites. Above a method, an asterisk marks a significantly higher RMSE than CCMT-WB on that site set and a dagger a significantly lower RMSE (95% paired site-bootstrap interval; Section IV-C).

By Köppen–Geiger climate group, CCMT-WB has the lowest test RMSE of the three methods in 11 of the 13 groups across the three depths, with its clearest advantage over the tree baselines at 20 cm in the tropical and the water-limited climates, whereas the tree baselines are most competitive at 5 cm on the OOF sites and in the temperate humid climates at 20 cm (Supplementary Table S2). By land cover and NDVI (Supplementary Tables S3 and S4), no land-cover class favors the same method significantly on both site sets, and the pooled error of all three methods increases with NDVI, which partly reflects the wetter and, on the test records, more variable conditions under denser vegetation, whereas the within-station correlation changes less.

## D. Temporal and Spatial Examples

Fig. 6 shows test estimates at stations with long, nearly continuous records. For each depth and for the dry and wet sites of Fig. 5, the station is selected by rule: among the test stations with at least 24 months of observations no more than 45 days apart (3 to 25 candidates per panel), it is the one whose CCMT-WB RMSE is the median. The estimates follow the observed wetting and drying at 5 and 20 cm (correlation of CCMT-WB with the observations 0.83–0.95 in the periods shown) and less closely at 50 cm (0.00 and 0.47). Their amplitude is reduced, and at the dry sites a site-level offset remains: the estimates lie above the observations (CCMT-WB bias +0.02, +0.08 and +0.06 $m^3/m^3$ at 5, 20 and 50 cm). At the wet sites the CCMT-WB bias is 0.00, −0.01 and −0.04 $m^3/m^3$. In most panels the four estimates lie closer to one another than to the observations, so the remaining error is dominated by offsets common to the methods. The exception is the 20 cm wet site, where CCMT-WB and CCMT follow the observations (RMSE 0.048 and 0.047 $m^3/m^3$), whereas both tree baselines are about 0.06–0.07 $m^3/m^3$ too dry (RMSE 0.082 and 0.080 $m^3/m^3$).

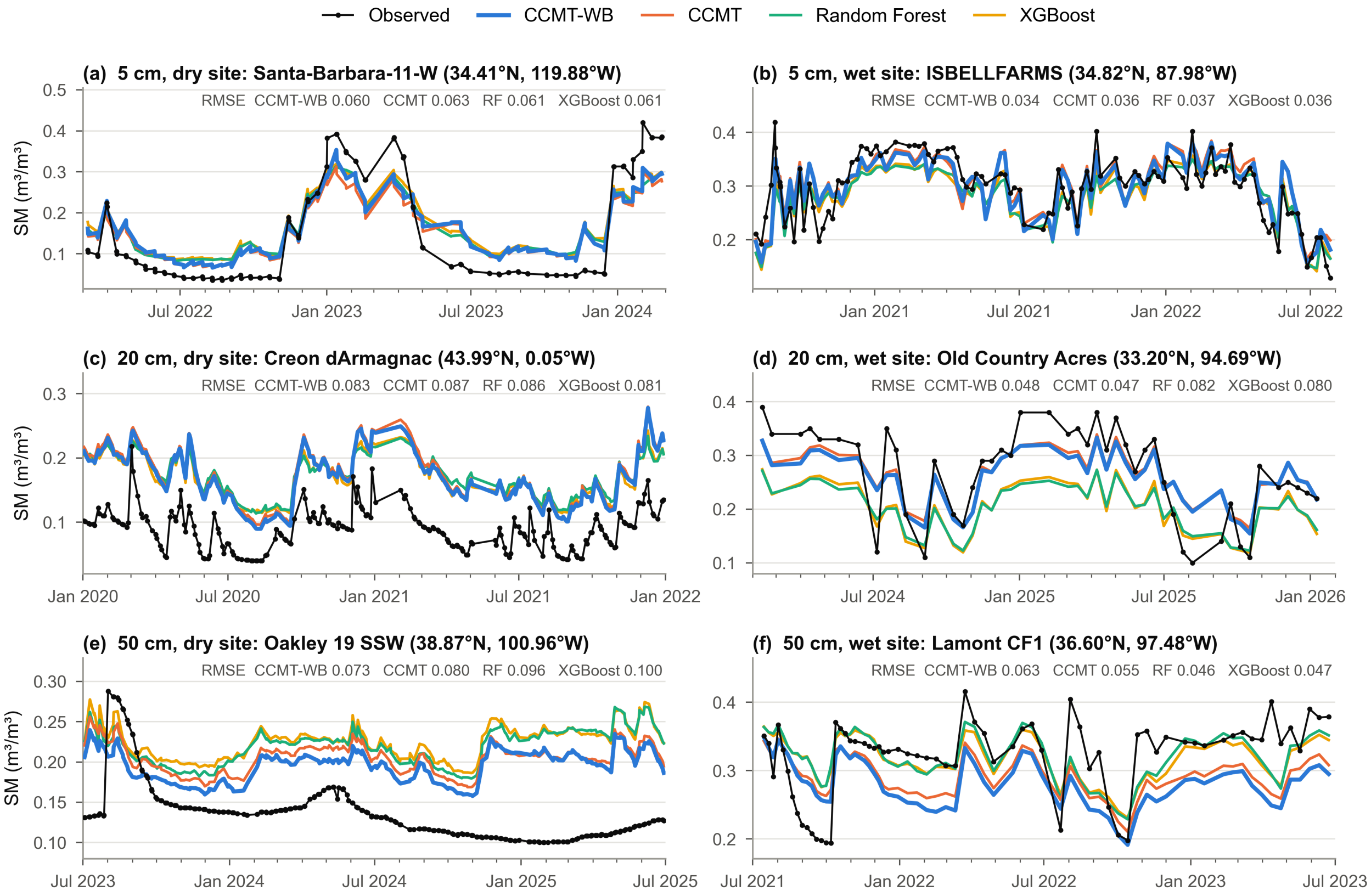

**Fig. 6.** Observed and estimated SM at test stations at (a), (b) 5, (c), (d) 20 and (e), (f) 50 cm; the left column shows a dry site and the right column a wet site (as defined in Fig. 5). The stations are selected by the rule of Section V-D, and the 24 months with the most observations are shown. RMSE values ($m^3/m^3$) refer to the records shown.

Fig. 7 shows CCMT-WB maps for Circleville, USA (9 June 2024), Göttingen, Germany (6 August 2024), Naqu on the Tibetan Plateau, China (16 August 2024), and Wankama, Niger (26 June 2024). The scenes cover irrigated fields and rangeland, a cropland-dominated landscape, high-elevation grassland, and Sahelian dryland, respectively. Each map averages the 25 models at that depth. The 1st–99th percentile ranges at 5 cm are 0.055–0.091, 0.223–0.312, 0.167–0.280 and 0.063–0.083 $m^3/m^3$, respectively. The maps show contrasts among fields and between vegetated and sparsely vegetated areas. In Circleville, single center-pivot fields are visible at 5 cm, and the irrigated cropland as a whole is most clearly distinguished from the surrounding rangeland at 20 cm, where its median exceeds that of the rangeland by 0.044 $m^3/m^3$ (0.009 $m^3/m^3$ at 5 cm and 0.034 $m^3/m^3$ at 50 cm). The maps show no straight edges along the boundaries of the 0.1° ERA5-Land cells that cross the scenes. Slope, aspect and the Landsat values enter at 30-m cells, as in the training records, and the maps therefore change in 30-m steps: neighboring 10-m cells differ on average by 0.001 to 0.009 $m^3/m^3$ across the boundaries of these cells and by 0.0003 to 0.002 $m^3/m^3$ inside them, and relative to the range of the map the steps are largest at 20 and 50 cm in Wankama (10% and 15% of the 1st–99th percentile range). In Göttingen, north–south stripes about 50 m apart, and in Circleville at 50 cm, east–west lines about 1 km apart, follow the slope derived from the elevation model. These patterns follow the grids of the inputs and are not interpreted. In Circleville, the median standard deviation of the 25 models at 5 cm is 0.013 $m^3/m^3$, about one third of the 1st–99th percentile range of the map; in the other scenes it is 0.014 to 0.033 $m^3/m^3$, between one quarter and two thirds of the range.

On the test records, station offsets, the mean errors of the individual stations, account for 64%, 70% and 76% of the squared error of CCMT-WB at 5, 20 and 50 cm (Supplementary Table S5). The estimates distinguish the mean wetness of different 10-km clusters (correlation between the cluster means of the estimates and of the observations 0.72, 0.70 and 0.56 on the test sites), but the test evidence within clusters is limited at 5 and 20 cm, with five and three clusters of at least five sites and within-cluster correlations of the site means of −0.07 [−0.28, 0.11] and 0.11 [−0.52, 0.52], and at 50 cm no test cluster has the five sites that the analysis requires (Supplementary Table S6). The maps of Fig. 7 therefore support differences between regions and between clusters of sites, whereas contrasts between locations a few kilometers apart are not confirmed by the in situ evaluation.

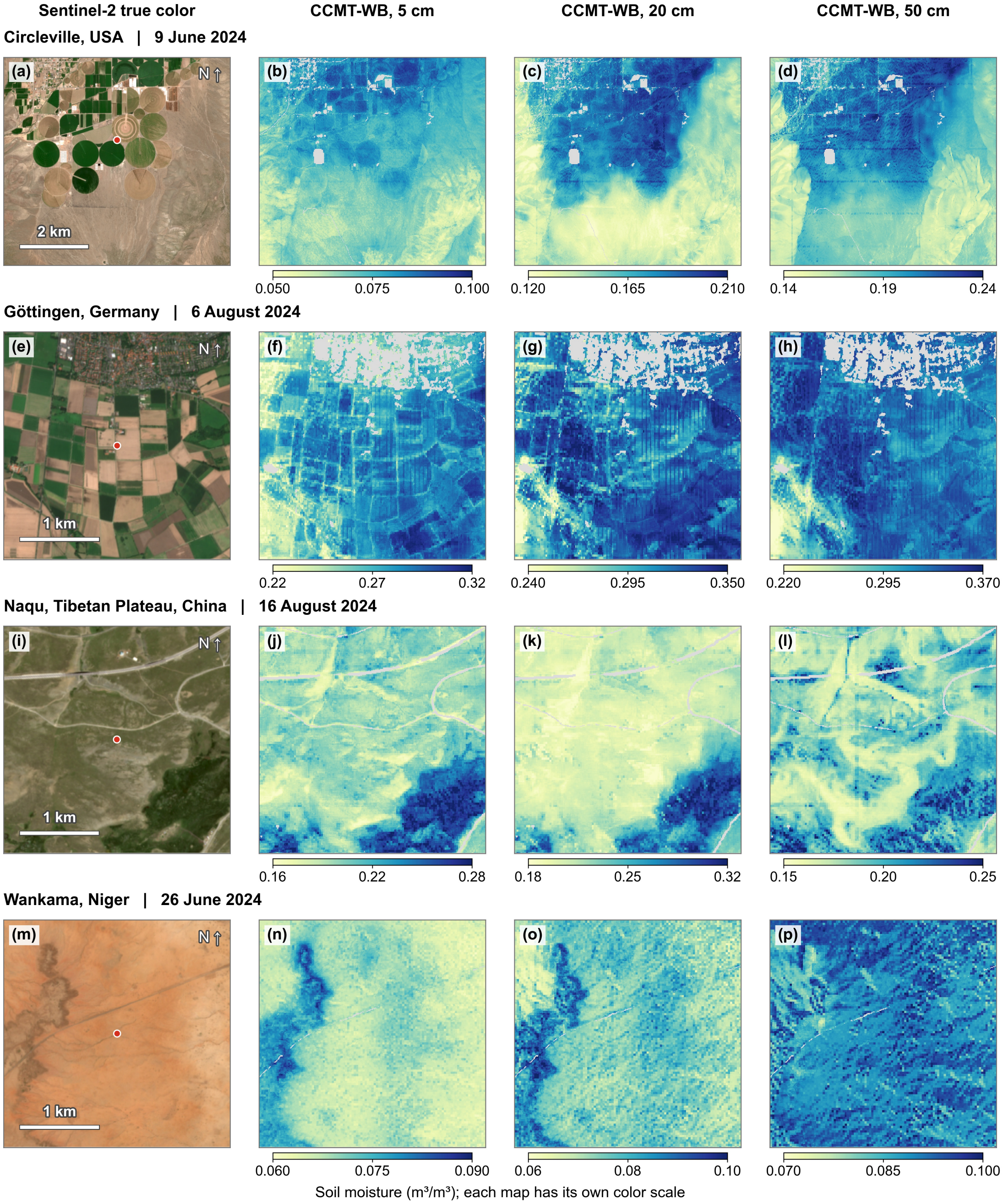

**Fig. 7.** CCMT-WB maps in four regions: (a)–(d) Circleville, USA; (e)–(h) Göttingen, Germany; (i)–(l) Naqu, Tibetan Plateau, China; (m)–(p) Wankama, Niger. Dates are shown above each row. Columns show Sentinel-2 true color and the 25-model mean SM at 5, 20 and 50 cm on the nominal 10-m grid. Circleville covers 7.0 × 6.4 km; the other scenes cover approximately 3 × 3 km. True-color imagery is from the map date except in Circleville (10 June 2024). Red circles mark stations. All panels are north-up; SM color scales are individual. Gray prediction pixels mask built-up areas, water or missing required inputs.

## E. Spatial Separation and Comparison With Existing Products

The test sites were split by $1° \times 1°$ cells according to whether a cell contains a training site of the same depth. At 5 cm, 125 of the 309 test sites lie in cells without training sites; there the RMSE of CCMT-WB is 0.0953 $m^3/m^3$, against 0.0661 $m^3/m^3$ in cells with training sites. The corresponding values are 0.0874 and 0.0787 $m^3/m^3$ at 20 cm (61 of 199 sites) and 0.1068 and 0.0877 $m^3/m^3$ at 50 cm (39 of 103 sites), and the other three methods show the same pattern. Accuracy is therefore lower in cells without training sites of the same depth, for every method. No test site lies within 10 km of a training site; the nearest training site is 10.0, 10.1 and 10.8 km away at the three depths, and the median distance is 37.8, 32.2 and 34.2 km.

The estimates were also compared with ERA5-Land [7], SMAP Level-4 Version 8 [76], [77], SMAP-HydroBlocks [14] and the SMAP/Sentinel-1 Level-2 product, Version 3 [10], [99], on the test records for which each product has a value (Table V; Supplementary Table S7 gives the full metrics). On the records for which ERA5-Land and SMAP Level-4 are both available, CCMT-WB has the lower RMSE at every depth (0.0781, 0.0838 and 0.0950 $m^3/m^3$ at 5, 20 and 50 cm, against 0.1300, 0.1436 and 0.1526 $m^3/m^3$ for ERA5-Land and 0.0907, 0.1160 and 0.1241 $m^3/m^3$ for SMAP Level-4). On the 5 cm test records in the conterminous United States for which SMAP-HydroBlocks is available, its RMSE is 0.0728 $m^3/m^3$, against 0.0602 $m^3/m^3$ for CCMT-WB. The SMAP/Sentinel-1 product was matched to the retrieval of the Sentinel-1 scene of each 5 cm record, and its 1 km and 3 km grids are evaluated on their own subsets of retrievals of recommended quality: the RMSE of the product is 0.0818 $m^3/m^3$ at 1 km and 0.0748 $m^3/m^3$ at 3 km, against 0.0635 and 0.0621 $m^3/m^3$ for CCMT-WB on the same records (CCMT-WB minus product −0.0183 $m^3/m^3$ [−0.0236, −0.0122] and −0.0128 $m^3/m^3$ [−0.0189, −0.0069]). On these two subsets, RF and XGBoost have RMSEs 0.0006 to 0.0013 $m^3/m^3$ lower than CCMT-WB, and the intervals of these differences include zero. The comparisons are not symmetric. The four methods are trained on in situ records of the same kind, whereas the products are not calibrated to these sites; the merging scheme of SMAP-HydroBlocks was, however, parameterized with in situ observations at 958 sites in the conterminous United States, so the test sites are not necessarily independent for that product. ERA5-Land and SMAP Level-4 represent cells of 9 to 11 km, and the SMAP Level-4 root-zone layer (0–100 cm) used at 20 and 50 cm does not match the probe depths; the SMAP/Sentinel-1 retrievals represent 1 or 3 km cells and refer to the SMAP overpass, a median of 12 h from the Sentinel-1 acquisition. The four methods also receive SMAP Level-4 anomalies as inputs, so they are not independent of that product.

**Table V. RMSE of Existing SM Products and of CCMT-WB, RF and XGBoost on Matched Test Records**

| Depth (cm) | Matched test records / sites | Product (layer) | RMSE ($m^3/m^3$) | | | |
| --- | --- | --- | --- | --- | --- | --- |
| | | | **Product** | **CCMT-WB** | **RF** | **XGBoost** |
| 5 | 47,213 / 303 | ERA5-Land (0–7 cm) | 0.1300 | **0.0781** | 0.0786 | 0.0789 |
| | | SMAP Level-4 (0–5 cm) | 0.0907 | | | |
| 20 | 27,670 / 194 | ERA5-Land (7–28 cm) | 0.1436 | **0.0838** | 0.0881 | 0.0868 |
| | | SMAP Level-4 (0–100 cm) | 0.1160 | | | |
| 50 | 16,718 / 102 | ERA5-Land (28–100 cm) | 0.1526 | **0.0950** | 0.0991 | 0.0990 |
| | | SMAP Level-4 (0–100 cm) | 0.1241 | | | |
| 5[a] | 5,917 / 119 | SMAP-HydroBlocks (0–5 cm) | 0.0728 | **0.0602** | 0.0626 | 0.0614 |
| 5[b] | 11,395 / 172 | SMAP/Sentinel-1, 1 km (0–5 cm) | 0.0818 | **0.0635** | 0.0624 | 0.0629 |
| 5[c] | 10,877 / 153 | SMAP/Sentinel-1, 3 km (0–5 cm) | 0.0748 | **0.0621** | 0.0607 | 0.0610 |

RMSE in $m^3/m^3$ on the test records for which the product has a value; on each set of records, the product and the three methods are evaluated on identical records, and ERA5-Land and SMAP Level-4 share the records of each depth for which both have a value. [a] 5 cm records in the conterminous United States (January 2016 to December 2019) with a SMAP-HydroBlocks value at its 30-m cell. [b] 5 cm records (January 2016 to June 2026) with a SMAP/Sentinel-1 retrieval of recommended quality on the 1 km grid from the Sentinel-1 scene of the record (acquisition within 1 h of the record), at the cell whose center is nearest to the station. [c] The same on the 3 km grid. Supplementary Table S7 adds ubRMSE, bias, within-station correlation and CCMT. RF, random forest. CCMT-WB in bold.

# VI. Discussion

## A. Role of the Water-Balance Branch

CCMT-WB represents water availability through both a learned meteorological sequence and a differentiable storage recurrence. The latter constrains snow partitioning, storage limitation, evapotranspiration and drainage before the learned SM readout. These equations are part of the prediction path and receive gradients from the retrieval loss. A small head maps the four process features and eight SMAP anomaly features to a residual that is added to the backbone output within the same network. Soil attributes condition the effective storage and recession parameters, while the neural backbone relates asynchronous satellite observations and image patches to environmental context. This coupling provides an explicit process representation within a flexible multimodal estimator.

The water-balance pathway gives the model an explicit representation of precipitation, snowmelt, evapotranspiration and drainage memory. CCMT-WB introduces a water-balance process that can be tested against mass conservation. The simulated storage satisfies the water budget and follows the observed wetting and drying at stations not used in training (Section V-B). Its most consistent predictive benefit is in the within-station SM dynamics at 50 cm, whereas its effect on absolute SM varies with depth and with the set of stations. This assessment uses the training-matched CCMT as the control, which receives the same second training stage without the branch (Section V-B). Station offsets account for 57% to 76% of the squared error and are largely common to the four methods (Section V-D; Supplementary Table S5), so pooled RMSE is dominated by a component that the methods share, and their differences in pooled RMSE are small relative to it. The water-balance branch and the image patches act on the temporal variation at a station, and their contributions therefore appear in the within-station metrics (Section V-B). The differences between CCMT-WB and CCMT combine the second training stage and the branch; CCMT-WB is significantly more accurate than CCMT at dry sites at 5 cm (test sites) and 50 cm (OOF sites) and at intermediate sites at 5 cm (OOF sites) and 20 cm (test sites), and CCMT is not significantly more accurate at the dry, intermediate or wet sites of any depth (Section V-C).

## B. Environmental Context and Spatial Support

Static context relates satellite responses to persistent soil and landscape properties, while the predicted shallow states and daily forcing provide antecedent information for deeper targets. The effective stores represent water-memory states rather than literal 5-, 20- and 50-cm soil layers. Out-of-fold upstream predictions connect the depths without supplying contemporaneous in situ measurements to the deeper estimator. Water conservation is enforced within the conceptual storage recurrence; a learned residual head connects its process features and the SMAP anomaly features to the final SM estimate.

The nominal 10-m output grid specifies sampling, not the effective spatial resolution of SM retrieval. On the EPSG:4326 grid used here, spacing is approximately 10 m north–south and 10 m × cos(latitude) east–west. Satellite bands have different native resolutions, and meteorological forcing, soil attributes and climate normals have coarser spatial support. For this reason these coarse inputs are interpolated bilinearly, in training and in mapping alike, so that cell boundaries do not appear as edges in the maps. Accordingly, the maps of Fig. 7 show no edges along the cell boundaries of the meteorological forcing. Image patches add neighborhood context (Section II-B): beyond the tabular values at the station cell, they improve the tracking of wetting and drying at a station and the wet-end estimates at 5 cm on both the OOF and the test records (Section V-B). Point-site evaluation assesses estimates at the sensors; it does not determine the smallest independently resolved moisture feature. Retrieval is retrospective because optical matching can include later scenes.

### C. Limitations

Performance is interpreted jointly across pooled accuracy, temporal agreement and moisture-range behavior. Dry-end and wet-end errors are considered alongside within-station and change correlation, rather than selecting only the diagnostics favorable to one method. At 5 cm CCMT-WB does not exceed the tree baselines in overall accuracy, and on the OOF records XGBoost is marginally more accurate (Table III). On the 20 cm OOF records both tree baselines have lower RMSE than CCMT-WB, and at wet sites the comparison with the tree baselines differs between the training-set and test sites (Section V-C). All four methods compress the observed range: on the 5 cm test set the slope of the least-squares fit of the estimates on the observations is 0.52 for CCMT-WB and between 0.48 and 0.51 for the other methods, and at 20 and 50 cm it is 0.40 and 0.27 for CCMT-WB (Fig. 4), so dry conditions are overestimated and wet conditions underestimated. Skill also declines with depth: at 50 cm the test $R^2$ of CCMT-WB is 0.20, so most of the variance among records remains unexplained. The comparison with the depth-specific tree baselines evaluates complete prediction pipelines; the comparison with the training-matched CCMT is the targeted assessment of the water-balance branch, and the comparison with CCMT measures the second training stage and the branch together.

The scatter plots summarize bias and predicted-versus-observed range, while the temporal diagnostics assess whether event responses and drying sequences are tracked. These complementary views distinguish changes in correlation from changes in prediction amplitude and help interpret depth-dependent errors.

Monitoring coverage remains concentrated in North America and Europe. Every test site lies at least 10 km from every training site, but accuracy is lower at test sites in 1° cells without training sites (Section V-E). Generalization therefore refers to new sites within this monitoring coverage. The nominal 10-m designation refers to the output sampling grid.

The evaluation supports the estimates more strongly between the 10-km clusters than within them (Section V-D). Because part of the observed difference between neighboring stations is specific to the sensor and its installation and cannot be represented by any 10-m input, this result does not show that the maps contain no real contrast at that scale; it shows that the in situ evaluation does not confirm such contrast. Differences between locations a few kilometers apart in the maps of Fig. 7 should therefore not be read as validated differences in SM. The spread of the 25 models underestimates the error at independent sites, with a root mean square about one third of the test RMSE, so the uncertainty of a map value is better described by empirical prediction intervals calibrated on out-of-fold absolute residuals with the quantile rule of split-conformal prediction [100], [101]; these intervals reach about the nominal coverage on the test set (Supplementary Table S8).

## VII. Conclusion

We proposed CCMT-WB for estimating SM at nominal depths of 5, 20 and 50 cm on a 10-m grid. The method combines center-preserving satellite image tokens, multimodal feature embeddings, daily meteorological memory, static-context attention, out-of-fold shallow predictions and differentiable water-balance dynamics within one network. A branch-free backbone is trained first, followed by joint optimization with a fresh water-balance branch and zero-initialized residual output. Group-balanced level loss and within-station change loss jointly train the predictor, with the branch trained by the change loss in the second stage, and stopping-site selection chooses between the best checkpoint and an averaged-weight state.

The three-depth evaluation compares CCMT-WB with RF and XGBoost and with its backbone without the water-balance branch. Pooled RMSE and $R^2$ characterize overall estimation skill, while temporal and moisture-range diagnostics describe complementary aspects of model behavior. At 5 cm, the RMSE of CCMT-WB does not differ significantly from those of the tree baselines, and CCMT-WB follows short-term changes significantly better. At 20 and 50 cm, it has the lowest test RMSE among the four methods in Table III, significantly lower than RF at 20 cm, follows short-term changes better than both tree baselines at 20 cm, and has the lowest dry-end error at every depth. On the test sites, which take no part in model development, it is significantly more accurate than both tree baselines at wet sites at 20 cm and at dry sites at 50 cm. CCMT-WB introduces a water-balance process that can be tested against mass conservation. Against a control that receives the same second training stage without the branch, its most consistent predictive benefit is in the within-station SM dynamics at 50 cm, whereas its effect on absolute SM varies with depth and with the set of stations. The framework connects fine-grid multimodal remote sensing with explicit daily water-storage processes for depth-resolved soil moisture estimation.

# Acknowledgment

The authors declare no conflict of interest. The authors conceived the study, developed the overall research approach and experimental design, and made all final methodological and interpretive decisions. Under their direction, Claude (Anthropic) assisted with technical analysis and methodological exploration, code implementation, execution of training and evaluation jobs, preparation of figures and tables, and manuscript drafting. GPT (OpenAI) assisted with code and result audits. Before including any result in the manuscript, the authors reviewed and approved the relevant code, outputs, and interpretation. The authors checked all reported results, reviewed and edited the entire manuscript, approved its final version, and take full responsibility for its accuracy and integrity.

# Data and Code Availability

Satellite, environmental and in situ sources are identified in Section II. The OASM-10 web platform (https://oasm-10.com/) provides on-demand soil moisture estimation at 5, 20 and 50 cm, with downloads of the resulting maps and time series. The OASM-10 product record [102] is https://doi.org/10.5281/zenodo.22779714, with repository https://github.com/RSNuo/OASM-10. The CCMT-WB release will include model and preprocessing code, image-patch extraction, site-role and site-cluster manifests, forcing provenance, shallow-input stacking, trained weights and the predictions supporting the tables of this paper. Source data will be distributed only where their access conditions permit; otherwise extraction code and identifiers will be provided. The version and checksums of the experiment package will be recorded in the release manifest.

# References

[1] S. Chatterjee, A. R. Desai, J. Zhu, P. A. Townsend, and J. Huang, “Soil moisture as an essential component for delineating and forecasting agricultural rather than meteorological drought,” *Remote Sens. Environ.*, vol. 269, Art. no. 112833, 2022, doi: 10.1016/j.rse.2021.112833.

[2] S. I. Seneviratne *et al.*, “Investigating soil moisture-climate interactions in a changing climate: A review,” *Earth-Sci. Rev.*, vol. 99, no. 3–4, pp. 125–161, 2010, doi: 10.1016/j.earscirev.2010.02.004.

[3] N. Xu, A. Daccache, A. Ahmadi, D. Houtz, and F. P. Perez-Barquero, “Soil moisture estimation with microwave remote sensing: a systematic review and meta-analysis,” *Int. J. Digit. Earth*, vol. 18, no. 1, pp. 1–27, 2025, doi: 10.1080/17538947.2025.2468413.

[4] W. Dorigo *et al.*, “ESA CCI Soil Moisture for improved Earth system understanding: State-of-the-art and future directions,” *Remote Sens. Environ.*, vol. 203, pp. 185–215, 2017, doi: 10.1016/j.rse.2017.07.001.

[5] D. Entekhabi *et al.*, “The soil moisture active passive (SMAP) mission,” *Proc. IEEE*, vol. 98, no. 5, pp. 704–716, 2010, doi: 10.1109/JPROC.2010.2043918.

[6] Y. H. Kerr, P. Waldteufel, J.-P. Wigneron, J. Martinuzzi, J. Font, and M. Berger, “Soil moisture retrieval from space: the Soil Moisture and Ocean Salinity (SMOS) mission,” *IEEE Trans. Geosci. Remote Sens.*, vol. 39, no. 8, pp. 1729–1735, 2001, doi: 10.1109/36.942551.

[7] J. Muñoz-Sabater *et al.*, “ERA5-Land: a state-of-the-art global reanalysis dataset for land applications,” *Earth Syst. Sci. Data*, vol. 13, no. 9, pp. 4349–4383, 2021, doi: 10.5194/essd-13-4349-2021.

[8] W. Wagner *et al.*, “The ASCAT soil moisture product: A review of its specifications, validation results, and emerging applications,” *Meteorol. Z.*, vol. 22, no. 1, pp. 5–33, 2013, doi: 10.1127/0941-2948/2013/0399.

[9] B. Bauer-Marschallinger *et al.*, “Toward global soil moisture monitoring with Sentinel-1: Harnessing assets and overcoming obstacles,” *IEEE Trans. Geosci. Remote Sens.*, vol. 57, no. 1, pp. 520–539, 2019, doi: 10.1109/TGRS.2018.2858004.

[10] N. N. Das *et al.*, “The SMAP and Copernicus Sentinel-1A/B microwave active-passive high resolution surface soil moisture product,” *Remote Sens. Environ.*, vol. 233, Art. no. 111380, 2019, doi: 10.1016/j.rse.2019.111380.

[11] D. Fan *et al.*, “A Sentinel-1 SAR-based global 1-km resolution soil moisture data product: Algorithm and preliminary assessment,” *Remote Sens. Environ.*, vol. 318, Art. no. 114579, 2025, doi: 10.1016/j.rse.2024.114579.

[12] Q. Han *et al.*, “Global long term daily 1 km surface soil moisture dataset with physics informed machine learning,” *Sci. Data*, vol. 10, no. 1, Art. no. 101, 2023, doi: 10.1038/s41597-023-02011-7.

[13] L. Lozac’h, H. Bazzi, N. Baghdadi, M. El Hajj, M. Zribi, and R. Cresson, “Sentinel-1/Sentinel-2-derived soil moisture product at plot scale (S2MP),” in *Proc. Mediterranean Middle-East Geosci. Remote Sens. Symp. (M2GARSS)*, pp. 168–171, 2020, doi: 10.1109/M2GARSS47143.2020.9105210.

[14] N. Vergopolan *et al.*, “SMAP-HydroBlocks, a 30-m satellite-based soil moisture dataset for the conterminous US,” *Sci. Data*, vol. 8, no. 1, Art. no. 264, 2021, doi: 10.1038/s41597-021-01050-2.

[15] Y. Zhang *et al.*, “Generation of global 1 km daily soil moisture product from 2000 to 2020 using ensemble learning,” *Earth Syst. Sci. Data*, vol. 15, no. 5, pp. 2055–2079, 2023, doi: 10.5194/essd-15-2055-2023.

[16] C. Zheng, L. Jia, and T. Zhao, “A 21-year dataset (2000-2020) of gap-free global daily surface soil moisture at 1-km grid resolution,” *Sci. Data*, vol. 10, no. 1, Art. no. 139, 2023, doi: 10.1038/s41597-023-01991-w.

[17] N. Baghdadi, M. El Hajj, M. Zribi, and S. Bousbih, “Calibration of the water cloud model at C-band for winter crop fields and grasslands,” *Remote Sens.*, vol. 9, no. 9, Art. no. 969, 2017, doi: 10.3390/rs9090969.

[18] S. C. Steele-Dunne, H. McNairn, A. Monsivais-Huertero, J. Judge, P.-W. Liu, and K. Papathanassiou, “Radar remote sensing of agricultural canopies: A review,” *IEEE J. Sel. Topics Appl. Earth Observ. Remote Sens.*, vol. 10, no. 5, pp. 2249–2273, 2017, doi: 10.1109/JSTARS.2016.2639043.

[19] I. Sandholt, K. Rasmussen, and J. Andersen, “A simple interpretation of the surface temperature/vegetation index space for assessment of surface moisture status,” *Remote Sens. Environ.*, vol. 79, no. 2–3, pp. 213–224, 2002, doi: 10.1016/S0034-4257(01)00274-7.

[20] J. Dong and T. E. Ochsner, “Soil texture often exerts a stronger influence than precipitation on mesoscale soil moisture patterns,” *Water Resour. Res.*, vol. 54, no. 3, pp. 2199–2211, 2018, doi: 10.1002/2017WR021692.

[21] J. E. Lawrence and G. M. Hornberger, “Soil moisture variability across climate zones,” *Geophys. Res. Lett.*, vol. 34, no. 20, Art. no. L20402, 2007, doi: 10.1029/2007GL031382.

[22] W. Dorigo *et al.*, “The International Soil Moisture Network: serving Earth system science for over a decade,” *Hydrol. Earth Syst. Sci.*, vol. 25, no. 11, pp. 5749–5804, 2021, doi: 10.5194/hess-25-5749-2021.

[23] A. Gruber *et al.*, “Validation practices for satellite soil moisture retrievals: What are (the) errors?,” *Remote Sens. Environ.*, vol. 244, Art. no. 111806, 2020, doi: 10.1016/j.rse.2020.111806.

[24] L. Grinsztajn, E. Oyallon, and G. Varoquaux, “Why do tree-based models still outperform deep learning on typical tabular data?,” in *Adv. Neural Inf. Process. Syst.*, vol. 35, pp. 507–520, 2022, doi: 10.52202/068431-0037.

[25] R. Shwartz-Ziv and A. Armon, “Tabular data: Deep learning is not all you need,” *Inf. Fusion*, vol. 81, pp. 84–90, 2022, doi: 10.1016/j.inffus.2021.11.011.

[26] L. Zhu, J. Dai, J. Jin, S. Yuan, Z. Xiong, and J. P. Walker, “Are the current expectations for SAR remote sensing of soil moisture using machine learning overoptimistic?,” *IEEE Trans. Geosci. Remote Sens.*, vol. 63, Art. no. 4501815, 2025, doi: 10.1109/TGRS.2025.3533927.

[27] C. Albergel *et al.*, “From near-surface to root-zone soil moisture using an exponential filter: an assessment of the method based on in-situ observations and model simulations,” *Hydrol. Earth Syst. Sci.*, vol. 12, no. 6, pp. 1323–1337, 2008, doi: 10.5194/hess-12-1323-2008.

[28] E. Babaeian, S. Paheding, N. Siddique, V. K. Devabhaktuni, and M. Tuller, “Estimation of root zone soil moisture from ground and remotely sensed soil information with multisensor data fusion and automated machine learning,” *Remote Sens. Environ.*, vol. 260, Art. no. 112434, 2021, doi: 10.1016/j.rse.2021.112434.

[29] A. A. Kasim *et al.*, “Remote sensing of root zone soil moisture: A review of methods and products,” *J. Hydrol.*, vol. 656, Art. no. 133002, 2025, doi: 10.1016/j.jhydrol.2025.133002.

[30] Y. Gorishniy, I. Rubachev, V. Khrulkov, and A. Babenko, “Revisiting deep learning models for tabular data,” in *Adv. Neural Inf. Process. Syst.*, vol. 34, pp. 18932–18943, 2021. [Online]. Available: https://proceedings.neurips.cc/paper/2021/file/9d86d83f925f2149e9edb0ac3b49229c-Paper.pdf

[31] X. Huang, A. Khetan, M. Cvitkovic, and Z. Karnin, “TabTransformer: Tabular data modeling using contextual embeddings,” arXiv:2012.06678, 2020, doi: 10.48550/arXiv.2012.06678.

[32] R. Liu, J. Ling, and H. Zhang, “SoftFormer: SAR-optical fusion transformer for urban land use and land cover classification,” *ISPRS J. Photogramm. Remote Sens.*, vol. 218, pp. 277–293, 2024, doi: 10.1016/j.isprsjprs.2024.09.012.

[33] N. Efremova, M. E. A. Seddik, and E. Erten, “Soil moisture estimation using Sentinel-1/-2 imagery coupled with CycleGAN for time-series gap filing,” *IEEE Trans. Geosci. Remote Sens.*, vol. 60, Art. no. 4705111, 2022, doi: 10.1109/TGRS.2021.3134127.

[34] L. N. Ndekelu *et al.*, “A time series deep learning algorithm for soil moisture retrieval from Sentinel-1 data using Transformer,” *Sci. Remote Sens.*, vol. 13, Art. no. 100414, 2026, doi: 10.1016/j.srs.2026.100414.

[35] D. H. Wolpert, “Stacked generalization,” *Neural Netw.*, vol. 5, no. 2, pp. 241–259, 1992, doi: 10.1016/S0893-6080(05)80023-1.

[36] C. Shen *et al.*, “Differentiable modelling to unify machine learning and physical models for geosciences,” *Nat. Rev. Earth Environ.*, vol. 4, no. 8, pp. 552–567, 2023, doi: 10.1038/s43017-023-00450-9.

[37] D. Feng, J. Liu, K. Lawson, and C. Shen, “Differentiable, learnable, regionalized process-based models with multiphysical outputs can approach state-of-the-art hydrologic prediction accuracy,” *Water Resour. Res.*, vol. 58, no. 10, Art. no. e2022WR032404, 2022, doi: 10.1029/2022WR032404.

[38] Z. Li, Q. Yuan, Q. Yang, J. Li, and T. Zhao, “Differentiable modeling for soil moisture retrieval by unifying deep neural networks and water cloud model,” *Remote Sens. Environ.*, vol. 311, Art. no. 114281, 2024, doi: 10.1016/j.rse.2024.114281.

[39] A. Koppa, D. Rains, P. Hulsman, R. Poyatos, and D. G. Miralles, “A deep learning-based hybrid model of global terrestrial evaporation,” *Nat. Commun.*, vol. 13, no. 1, Art. no. 1912, 2022, doi: 10.1038/s41467-022-29543-7.

[40] Montana Climate Office, “Montana Mesonet living data archive,” University of Montana. Accessed: Oct. 28, 2026. [Online]. Available: https://data2.climate.umt.edu/mesonet/data/

[41] Texas Water Development Board, “TexMesonet.” Accessed: Oct. 28, 2026. [Online]. Available: https://www.texmesonet.org/

[42] Wisconet, “Wisconsin Environmental Mesonet (Wisconet),” University of Wisconsin–Madison. Accessed: Oct. 29, 2026. [Online]. Available: https://wisconet.wisc.edu/

[43] M. Zeri *et al.*, “Tools for communicating agricultural drought over the Brazilian semiarid using the soil moisture index,” *Water*, vol. 10, no. 10, Art. no. 1421, 2018, doi: 10.3390/w10101421.

[44] M. Zeri, “A soil moisture dataset over the Brazilian semiarid region,” Mendeley Data, V2, 2020, doi: 10.17632/xrk5rfcpvg.2.

[45] M. Rojas, “Iowa Flood Center - Hydrologic Monitoring Network (Hydrostations),” HydroShare, 2026. Accessed: Nov. 12, 2026. [Online]. Available: https://www.hydroshare.org/resource/50c4ad3248864a03845c671ff8da968b/

[46] M. Cosh and L. McKee, “Choptank Experimental Watershed Soil Moisture Network,” Ag Data Commons, 2023, doi: 10.15482/USDA.ADC/1528550.

[47] M. D. Schulze, C. Daly, and W. A. McKee, “Soil moisture and soil temperature from benchmark stations at the HJ Andrews Experimental Forest, 1987 to present,” Environmental Data Initiative, 2025, doi: 10.6073/pasta/c9a3f6f141fd64b87420d5034c3edcaa.

[48] E. Bam, R. Brannen, S. Budhathoki, A. Ireson, C. Spence, and G. Van der Kamp, “Atmospheric, soil, surface and groundwater data from the St Denis National Wildlife Area, Saskatchewan, Canada,” Federated Research Data Repository, 2018, doi: 10.20383/101.0115.

[49] F. Pohl, M. Schrön, C. Rebmann, and A. Hildebrandt, “Long-term soil moisture measurements and upscaled plot-level averages from a temperate deciduous forest in Germany (Hohes Holz, DE-HoH, 2014–2024),” Zenodo, Nov. 5, 2025, doi: 10.5281/zenodo.17531749.

[50] A. Zandonai *et al.*, “Six years of soil water content time series along an elevational transect in the Italian Alps,” PANGAEA, 2024, doi: 10.1594/PANGAEA.964704.

[51] J. Beringer *et al.*, “An introduction to the Australian and New Zealand flux tower network – OzFlux,” *Biogeosciences*, vol. 13, no. 21, pp. 5895–5916, 2016, doi: 10.5194/bg-13-5895-2016.

[52] M. Ueyama *et al.*, “The JapanFlux2024 dataset for eddy covariance observations covering Japan and East Asia from 1990 to 2023,” *Earth Syst. Sci. Data*, vol. 17, no. 8, pp. 3807–3833, 2025, doi: 10.5194/essd-17-3807-2025.

[53] K. Takagi and Y. Takahashi, “JapanFlux2024 JP-Tef CC-LaG Teshio Experimental Forest,” Arctic Data archive System (ADS), Japan, Version 1.00, 2025, doi: 10.17592/001.2024121016.

[54] H. Iwata, “JapanFlux2024 JP-Nkm Nishikoma site,” Arctic Data archive System (ADS), Japan, Version 1.00, 2025, doi: 10.17592/001.2024102231.

[55] Y. Ma *et al.*, “Dataset of spatially extensive long-term quality-assured land–atmosphere interactions over the Tibetan Plateau,” *Earth Syst. Sci. Data*, vol. 16, no. 6, pp. 3017–3043, 2024, doi: 10.5194/essd-16-3017-2024.

[56] S. Liu *et al.*, “A dataset of energy, water vapor, and carbon exchange observations in oasis–desert areas from 2012 to 2021 in a typical endorheic basin,” *Earth Syst. Sci. Data*, vol. 15, no. 11, pp. 4959–4981, 2023, doi: 10.5194/essd-15-4959-2023.

[57] S. Liu *et al.*, “Energy, water vapor and carbon exchange observations in oasis-desert areas of Heihe river basin (2012–2021),” National Tibetan Plateau / Third Pole Environment Data Center, 2023, doi: 10.11888/Terre.tpdc.300441.

[58] M. Li, K. Wang, J. Kang, K. Wang, P. Ning, and W. Xu, “A dataset of meteorological, moisture, and soil monitoring indicators for the national agricultural green development environmental monitoring network in Quzhou County, 2021–2023,” Science Data Bank, Version V1, 2024, doi: 10.57760/sciencedb.j00001.01059.

[59] J. Wang, “Dataset of in situ soil moisture and temperature in Genhe watershed (2016–2018) and Saihanba (2018–2019) area over China,” Mendeley Data, Version 1, 2020, doi: 10.17632/hj22ymt7xj.1.

[60] C. Vilas Boas dos Santos *et al.*, “In situ surface soil water content and precipitation dataset from a preserved Caatinga area in the Brazilian semi-arid region,” Mendeley Data, Version 1, 2026, doi: 10.17632/p336chf7f5.1.

[61] R. Morrison *et al.*, “High temporal resolution meteorology and soil physics observations from INCOMPASS land surface stations in India, 2016 to 2018,” NERC Environmental Information Data Centre, 2019, doi: 10.5285/c5e72461-c61f-4800-8bbf-95c85f74c416.

[62] W. A. Dorigo *et al.*, “Global automated quality control of in situ soil moisture data from the International Soil Moisture Network,” *Vadose Zone J.*, vol. 12, no. 3, pp. 1–21, 2013, doi: 10.2136/vzj2012.0097.

[63] N. Gorelick, M. Hancher, M. Dixon, S. Ilyushchenko, D. Thau, and R. Moore, “Google Earth Engine: Planetary-scale geospatial analysis for everyone,” *Remote Sens. Environ.*, vol. 202, pp. 18–27, 2017, doi: 10.1016/j.rse.2017.06.031.

[64] R. Torres *et al.*, “GMES Sentinel-1 mission,” *Remote Sens. Environ.*, vol. 120, pp. 9–24, 2012, doi: 10.1016/j.rse.2011.05.028.

[65] M. Drusch *et al.*, “Sentinel-2: ESA’s optical high-resolution mission for GMES operational services,” *Remote Sens. Environ.*, vol. 120, pp. 25–36, 2012, doi: 10.1016/j.rse.2011.11.026.

[66] D. P. Roy *et al.*, “Landsat-8: Science and product vision for terrestrial global change research,” *Remote Sens. Environ.*, vol. 145, pp. 154–172, 2014, doi: 10.1016/j.rse.2014.02.001.

[67] K. J. Beven and M. J. Kirkby, “A physically based, variable contributing area model of basin hydrology,” *Hydrol. Sci. Bull.*, vol. 24, no. 1, pp. 43–69, 1979, doi: 10.1080/02626667909491834.

[68] European Space Agency and Airbus, “Copernicus DEM,” European Space Agency, 2022, doi: 10.5270/ESA-c5d3d65.

[69] T. Tadono *et al.*, “Generation of the 30 m-mesh global digital surface model by ALOS PRISM,” *Int. Arch. Photogramm. Remote Sens. Spatial Inf. Sci.*, vol. XLI-B4, pp. 157–162, 2016, doi: 10.5194/isprs-archives-XLI-B4-157-2016.

[70] T. Hengl *et al.*, “SoilGrids250m: Global gridded soil information based on machine learning,” *PLoS ONE*, vol. 12, no. 2, Art. no. e0169748, 2017, doi: 10.1371/journal.pone.0169748.

[71] R. J. Hijmans, S. E. Cameron, J. L. Parra, P. G. Jones, and A. Jarvis, “Very high resolution interpolated climate surfaces for global land areas,” *Int. J. Climatol.*, vol. 25, no. 15, pp. 1965–1978, 2005, doi: 10.1002/joc.1276.

[72] R. J. Zomer, J. Xu, and A. Trabucco, “Version 3 of the Global Aridity Index and Potential Evapotranspiration Database,” *Sci. Data*, vol. 9, no. 1, Art. no. 409, 2022, doi: 10.1038/s41597-022-01493-1.

[73] J. T. Abatzoglou, S. Z. Dobrowski, S. A. Parks, and K. C. Hegewisch, “TerraClimate, a high-resolution global dataset of monthly climate and climatic water balance from 1958–2015,” *Sci. Data*, vol. 5, no. 1, Art. no. 170191, 2018, doi: 10.1038/sdata.2017.191.

[74] D. Zanaga *et al.*, “ESA WorldCover 10 m 2021 v200,” Zenodo, 2022, doi: 10.5281/zenodo.7254221.

[75] R. G. Allen, L. S. Pereira, D. Raes, and M. Smith, *Crop evapotranspiration—Guidelines for computing crop water requirements*, FAO Irrigation and Drainage Paper 56. Rome, Italy: FAO, 1998. [Online]. Available: https://www.fao.org/4/x0490e/x0490e00.htm

[76] R. H. Reichle *et al.*, “Version 4 of the SMAP Level-4 soil moisture algorithm and data product,” *J. Adv. Model. Earth Syst.*, vol. 11, no. 10, pp. 3106–3130, 2019, doi: 10.1029/2019MS001729.

[77] R. Reichle *et al.*, “SMAP L4 global 3-hourly 9 km EASE-Grid surface and root zone soil moisture geophysical data,” SPL4SMGP, Version 8, NASA NSIDC DAAC, 2025, doi: 10.5067/T5RUATAQREF8.

[78] D. R. Roberts *et al.*, “Cross-validation strategies for data with temporal, spatial, hierarchical, or phylogenetic structure,” *Ecography*, vol. 40, no. 8, pp. 913–929, 2017, doi: 10.1111/ecog.02881.

[79] P. Ploton *et al.*, “Spatial validation reveals poor predictive performance of large-scale ecological mapping models,” *Nat. Commun.*, vol. 11, no. 1, Art. no. 4540, 2020, doi: 10.1038/s41467-020-18321-y.

[80] R. Valavi, J. Elith, J. J. Lahoz-Monfort, and G. Guillera-Arroita, “blockCV: An R package for generating spatially or environmentally separated folds for k-fold cross-validation of species distribution models,” *Methods Ecol. Evol.*, vol. 10, no. 2, pp. 225–232, 2019, doi: 10.1111/2041-210X.13107.

[81] Y. Gorishniy, I. Rubachev, and A. Babenko, “On embeddings for numerical features in tabular deep learning,” in *Adv. Neural Inf. Process. Syst.*, vol. 35, pp. 24991–25004, 2022, doi: 10.52202/068431-1812.

[82] D. Hendrycks and K. Gimpel, “Gaussian error linear units (GELUs),” arXiv:1606.08415, 2016, doi: 10.48550/arXiv.1606.08415.

[83] J. L. Ba, J. R. Kiros, and G. E. Hinton, “Layer normalization,” arXiv:1607.06450, 2016, doi: 10.48550/arXiv.1607.06450.

[84] A. Vaswani *et al.*, “Attention is all you need,” in *Adv. Neural Inf. Process. Syst.*, vol. 30, 2017. [Online]. Available: https://proceedings.neurips.cc/paper_files/paper/2017/hash/3f5ee243547dee91fbd053c1c4a845aa-Abstract.html

[85] R. Xiong *et al.*, “On layer normalization in the Transformer architecture,” in *Proc. 37th Int. Conf. Mach. Learn. (ICML)*, PMLR, vol. 119, pp. 10524–10533, 2020. [Online]. Available: https://proceedings.mlr.press/v119/xiong20b.html

[86] C. J. Tucker, “Red and photographic infrared linear combinations for monitoring vegetation,” *Remote Sens. Environ.*, vol. 8, no. 2, pp. 127–150, 1979, doi: 10.1016/0034-4257(79)90013-0.

[87] E. H. Wilson and S. A. Sader, “Detection of forest harvest type using multiple dates of Landsat TM imagery,” *Remote Sens. Environ.*, vol. 80, no. 3, pp. 385–396, 2002, doi: 10.1016/S0034-4257(01)00318-2.

[88] G. Liu, F. A. Reda, K. J. Shih, T.-C. Wang, A. Tao, and B. Catanzaro, “Image inpainting for irregular holes using partial convolutions,” in *Computer Vision–ECCV 2018, Lecture Notes in Computer Science*, vol. 11215, pp. 89–105, 2018, doi: 10.1007/978-3-030-01252-6_6.

[89] I.-K. Yeo and R. A. Johnson, “A new family of power transformations to improve normality or symmetry,” *Biometrika*, vol. 87, no. 4, pp. 954–959, 2000, doi: 10.1093/biomet/87.4.954.

[90] F. Pedregosa *et al.*, “Scikit-learn: machine learning in Python,” *J. Mach. Learn. Res.*, vol. 12, pp. 2825–2830, 2011. [Online]. Available: https://jmlr.org/papers/v12/pedregosa11a.html

[91] I. Loshchilov and F. Hutter, “Decoupled weight decay regularization,” in *Proc. Int. Conf. Learn. Represent. (ICLR)*, 2019. [Online]. Available: https://openreview.net/forum?id=Bkg6RiCqY7

[92] I. Loshchilov and F. Hutter, “SGDR: Stochastic gradient descent with warm restarts,” in *Proc. Int. Conf. Learn. Represent. (ICLR)*, 2017. [Online]. Available: https://openreview.net/forum?id=Skq89Scxx

[93] P. Izmailov, D. Podoprikhin, T. Garipov, D. Vetrov, and A. G. Wilson, “Averaging weights leads to wider optima and better generalization,” in *Proc. 34th Conf. Uncertainty Artif. Intell. (UAI)*, PMLR, vol. R16, pp. 875–884, 2018. [Online]. Available: https://proceedings.mlr.press/r16/izmailov18a.html

[94] R. Hock, “Temperature index melt modelling in mountain areas,” *J. Hydrol.*, vol. 282, no. 1–4, pp. 104–115, 2003, doi: 10.1016/S0022-1694(03)00257-9.

[95] L. Breiman, “Random forests,” *Mach. Learn.*, vol. 45, no. 1, pp. 5–32, 2001, doi: 10.1023/A:1010933404324.

[96] T. Chen and C. Guestrin, “XGBoost: A scalable tree boosting system,” in *Proc. 22nd ACM SIGKDD Int. Conf. Knowl. Discovery Data Mining*, pp. 785–794, 2016, doi: 10.1145/2939672.2939785.

[97] H. E. Beck, N. E. Zimmermann, T. R. McVicar, N. Vergopolan, A. Berg, and E. F. Wood, “Present and future Köppen-Geiger climate classification maps at 1-km resolution,” *Sci. Data*, vol. 5, no. 1, Art. no. 180214, 2018, doi: 10.1038/sdata.2018.214.

[98] C. A. Field and A. H. Welsh, “Bootstrapping clustered data,” *J. R. Stat. Soc. B*, vol. 69, no. 3, pp. 369–390, 2007, doi: 10.1111/j.1467-9868.2007.00593.x.

[99] N. Das *et al.*, “SMAP/Sentinel-1 L2 radiometer/radar 30-second scene 3 km EASE-Grid soil moisture,” SPL2SMAP_S, Version 3, NASA NSIDC DAAC, 2020, doi: 10.5067/ASB0EQO2LYJV.

[100] V. Vovk, A. Gammerman, and G. Shafer, *Algorithmic Learning in a Random World*. New York, NY, USA: Springer, 2005, doi: 10.1007/b106715.

[101] J. Lei, M. G’Sell, A. Rinaldo, R. J. Tibshirani, and L. Wasserman, “Distribution-free predictive inference for regression,” *J. Amer. Statist. Assoc.*, vol. 113, no. 523, pp. 1094–1111, 2018, doi: 10.1080/01621459.2017.1307116.

[102] N. Xu, A. Daccache, and A. Ahmadi, “OASM-10 globally deployable soil moisture at 5, 20 and 50 cm on a nominal 10 m grid: release package (code and product reference models),” Zenodo, Version 1.0, 2026, doi: 10.5281/zenodo.22779714.

*Supplementary Material*

# Context-Conditioned Multimodal Transformer With Water-Balance Dynamics for Multi-Depth Soil Moisture Estimation on a 10-m Grid

Nuo Xu[1], Andre Daccache[1*], and Arman Ahmadi[2]

[1] Department of Biological and Agricultural Engineering, University of California, Davis, CA 95616, USA
[2] Department of Environmental Science, Policy, and Management, University of California, Berkeley, CA 94720, USA
* Corresponding author: adaccache@ucdavis.edu

This supplement gives the in situ data sources and quality control (Text S1), the input features (Text S2), the preprocessing and training settings (Text S3) and the diagnostic metrics (Text S4) of the main article, and further results: the errors at the dry and wet ends (Text S5), the accuracy by climate (Text S6) and by land cover and vegetation (Text S7), the composition of the error and the spatial skill within clusters (Text S8), the full comparison with existing products (Text S9) and the prediction intervals (Text S10). RMSE, ubRMSE and bias are in $m^3/m^3$. References use the numbering of the main article.

## Text S1. In situ data sources and quality control

The ISMN records [22] come from 50 networks: AMMA-CATCH, ARM, Berlin, BIEBRZA_S-1, COSMOS, CW3E, DWD, FLUXNET-AMERIFLUX, FMI, FR_Aqui, GROW, HOAL, HOBE, HYDROL-NET_PERUGIA, IPE, iRON, KIHS_SMC, LAB-net, LABFLUX, MAQU, MOL-RAO, NAQU, NGARI, NVE, OZNET, PBO_H2O, REMEDHUS, RISMA, ROMPS, RSMN, Ru_CFR, SCAN, SD_DEM, SKKU, SMN-SDR, SMOSMANIA, SNOTEL, SOILSCAPE, SONTE-China, STEMS, TAHMO, TERENO, TWENTE, TxSON, UMBRIA, USCRN, VDS, WATERLINE, WEGENERNET and XMS-CAT. Each record is the reading of one sensor at the nominal depth, and no vertical interpolation is applied. At 5 cm, two kinds of ISMN sensors are used: point sensors at the nominal depth, which ISMN reports as 0.05 m or as 0.0508 m (2 in), and sensors whose reported measurement interval includes 0.05 m, most often 0–0.05 or 0–0.10 m. At 20 and 50 cm, ISMN point sensors at 0.20 or 0.2032 m (8 in) and at 0.50 or 0.508 m (20 in) are used. From the other sources, sensors with documented depths of 5, 20 and 50 cm are used.

All sources pass the same cleaning steps. Units are converted to $m^3/m^3$ and time stamps to UTC, and sensor depths and station coordinates are checked against the documentation of the provider. Where a source reports several values within an hour, the earliest accepted value is kept; values are neither averaged nor interpolated. Quality information of the provider is used wherever it exists: ISMN observations are used when they carry the ISMN quality flag G [62], Montana Mesonet values come from the quality-controlled (level 2) hourly archive of the provider, and at Val Mazia, Hohes Holz, HJ Andrews, the TERN/OzFlux sites and the Tibetan Plateau stations only values that the provider marks as accepted are kept, without gap-filled values; at the Heihe stations, values that the provider marks as suspicious are removed. Values outside 0–0.6 $m^3/m^3$ are excluded. Frozen conditions are removed: ISMN flags them, and at the other sources an observation is removed when the soil temperature measured at its depth is below 0 °C or when the ERA5-Land air temperature or the ERA5-Land soil temperature of the corresponding layer is below 0 °C at the site in that hour [7]. Series without quality flags for the single values pass fixed rules. For the Iowa Flood Center, Choptank, Quzhou, St. Denis, JapanFlux2024, Heihe, Genhe, Saihanba, Petrolina and INCOMPASS series, the rules remove exact zeros, isolated spikes (a value that differs by at least 0.10 $m^3/m^3$ from both neighboring values within 3 h while these two agree within 0.02 $m^3/m^3$) and runs of one identical value that last at least 48 h, and a series must keep at least 100 values. For TexMesonet, Wisconet and CEMADEN, the rules remove exact zeros, spikes of the same definition, values that remain identical for at least 7 days while at least 20 mm of rain falls or for at least 30 days, 30-day periods in which the daily means vary by no more than 0.005 $m^3/m^3$ although at least 40 mm of rain falls, stations with fewer than 100 remaining hourly values and stations without dynamics (5th–95th percentile range below 0.02 $m^3/m^3$). The measured series of all sources except TexMesonet, Wisconet, CEMADEN, HJ Andrews, the Heihe stations and the TERN/OzFlux sites Warra and Calperum pass a quality screen as well, which removes readings that remain stuck at one value, zero readings in non-arid climates, probes that contradict colocated probes and do not respond to rainfall, and broken segments confirmed by a station-by-station review against rainfall; differences in moisture level between neighboring stations are not used as a criterion. This screen removes 5,088 records at 5 cm, 365 at 20 cm and 573 at 50 cm. The CCMT-WB release will list the accepted sources and the records used by every model.

## Text S2. Input features

Satellite, terrain, soil, climate, land-cover and meteorological inputs are extracted with Google Earth Engine [63]. CCMT, CCMT-WB and the tree baselines share the SAR, optical–thermal, timing and static predictor definitions below. The SAR group comprises VV, VH, VH − VV and the ellipsoid-referenced incidence angle of Sentinel-1 IW GRD scenes [64]. The optical–thermal group comprises ten Sentinel-2 Level-2A bands, seven Landsat 8/9 Collection 2 Level-2 bands and the Landsat normalized difference vegetation and moisture indices [65], [66]. Landsat digital numbers are converted to surface reflectance and to surface temperature in kelvin with the Collection 2 scale factors and offsets, and the two indices are computed from reflectance; an index is missing when one of its reflectances is not positive. The tabular Sentinel values of a record are taken from its own image patch (below): the Sentinel-1 values are the means of the dB bands over the $3 \times 3$ cells around the patch center, and the Sentinel-2 values are those of the center cell; Landsat values are sampled at the station point at 30-m scale. Both optical sensors are required within $\pm 14$ days of the target time, with scene-cloud and QA masking; the optical data are asynchronous observations, not a regular sequence. The timing group holds the fractional-day acquisition lags of both optical sensors and the sine and cosine of $2\pi\ \mathrm{DOY}/365$, where DOY is the day of year. At 5 cm, it also holds $\ln(1 + P)$ for the 7-, 30- and 90-day ERA5-Land precipitation totals [7]. Every record has a cut time $c$, the earlier of the measurement time and the Sentinel-1 acquisition time, rounded down to the hour, and the precipitation totals are hourly sums that end at $c$. Optical images may follow the target time, so the task is retrospective retrieval, not forecasting.

Static context comprises fifteen numeric inputs and one categorical input. Five numeric inputs are derived from Copernicus GLO-30 with ALOS AW3D30 gap filling [68], [69]: elevation, slope, the sine and cosine of aspect, and a slope-only wetness transform $-\ln(\tan \beta + 0.001)$. The last is a proxy inspired by the slope term of the topographic wetness index (TWI) [67]. The next four are OpenLandMap clay, sand, soil organic carbon (SOC) and bulk density [70], interpolated bilinearly to the site and linearly between the mapped depths to the sensor depth (5, 20 or 50 cm). Six are climate normals, also interpolated bilinearly: annual mean temperature, annual precipitation and precipitation seasonality from WorldClim [71], the aridity index [72], and the mean annual reference evapotranspiration and climatic water deficit of 2001–2020 from TerraClimate [73]. The categorical input is the WorldCover v200 land-cover class [74]. These attributes are fixed over the study period; they describe the environment, not moisture at the target time. In total, the tabular predictors of a record comprise 45 numeric inputs at 5 cm (4 SAR, 19 optical–thermal, 7 timing, 15 static), 43 at 20 cm and 44 at 50 cm. At 20 and 50 cm the three rainfall descriptors are removed. At 20 cm the predicted 5 cm SM is added, and at 50 cm the predicted 5 and 20 cm SM are added (Section III-E of the main article). The tree baselines use the same depth-specific tabular predictors, including both predicted shallow states at 50 cm (Section IV-A of the main article).

Each record also has one Sentinel-1 patch and one Sentinel-2 patch, which CCMT and CCMT-WB encode directly (Section III-C of the main article). The tree baselines use 197 fixed image-summary features from the same imagery at every depth. For each of 14 channels (VV, VH, the ten Sentinel-2 bands, and the normalized difference vegetation index (NDVI) and normalized difference moisture index (NDMI) computed per cell), they comprise the center-cell value and, over the central windows of $3 \times 3$, $9 \times 9$, $27 \times 27$ and $31 \times 31$ cells, the mean, the standard deviation and the difference between the center value and the mean (182 features; valid cells only, with the Sentinel-1 means computed in linear power and expressed in dB). Ten further features give the validity of the center cell and the valid fraction of each window for both sensors, and five give the snow flag of the center cell and the snow fraction of each window of the Sentinel-2 patch. Each patch is cut from the Sentinel-1 or Sentinel-2 scene matched to the record and is addressed by its Earth Engine asset ID. Patches are sampled by nearest neighbor on an EPSG:4326 grid with the $8.98 \times 10^{-5}$° spacing of the 10-m output grid. A cell is therefore about 10 m north–south and 10 m × cos(latitude) east–west. Each patch has 31 × 31 cells centered on the site and spans about 310 m north–south and 240 m east–west at 40° N. The Sentinel-1 patch holds VV and VH in dB, and a cell is invalid where either band is masked. The Sentinel-2 patch holds the ten Level-2A bands scaled by $10^{-4}$, with the 20-m bands nearest-sampled onto the same grid. A Sentinel-2 cell is invalid where any band lacks data or where the scene classification (SCL) is missing or in class 0, 1, 3, 8, 9 or 10. For scenes acquired up to 24 January 2022, QA60 cloud bits 10 and 11 also invalidate cells. Snow cells (SCL 11) stay valid and are marked in a binary snow channel. The patches are stored as float16 arrays, with the same grid, crop and masks in the training set and the test set. Because the tabular Sentinel values are read from the patch, the tabular stream and the image stream describe the same sample. Where the center cell of the Sentinel-2 patch is invalid, the nearest cloud-free acquisition within ±14 days supplies the tabular Sentinel-2 values and their lag; where none exists, these values are missing. The tabular values and the center token enter the network as separate inputs, and the extraction is applied identically to the training and test sets.

CCMT, CCMT-WB and the tree baselines receive daily precipitation P and reference evapotranspiration $ET_0$ in mm $day^{-1}$, and 2-m air temperature T in °C, as a sequence of 365 daily steps derived from ERA5-Land [7], [63]. All ERA5-Land fields are interpolated bilinearly to the site instead of being read from the 0.1° cell that contains it, so that estimates do not change abruptly at cell boundaries when the model is applied to a map. Precipitation and solar radiation are aligned to the physical UTC day using hourly accumulation timestamps; temperature is converted from kelvin. $ET_0$ is calculated using daily FAO-56 Penman–Monteith [75] with temperature, dewpoint-derived vapor pressure, wind, radiation and surface pressure, the latitude and elevation of the site, grass albedo 0.23 and zero daily soil heat flux. The sequence consists of the 364 complete UTC days before the day of the cut time c and a last step that covers that day from 00:00 UTC to c (precipitation accumulated and temperature averaged over these hours; $ET_0$ scaled by the elapsed fraction of the day), so no meteorological information from after the cut time enters an estimate. The networks and the tree baselines also receive SMAP Level-4 Version 8 surface (0–5 cm) and root-zone (0–100 cm) SM [76], [77] as 365 daily anomalies aligned with this sequence. The 3-hourly fields are interpolated bilinearly to the site; a daily value is the mean of the eight windows of a UTC day, and the last step is the latest window that ends at or before c. Each value is standardized by the mean and standard deviation of the site’s own series over 1 April 2015 to 31 March 2025, so these inputs describe departures from the typical state at the site rather than the SM level of the 9-km product; days without SMAP data take the site’s day-of-year climatology. Incomplete forcing or invalid branch soil inputs set the water-balance residual of CCMT-WB (Section III-G of the main article) to zero. In these cases, the neural meteorological fields use a zero-filled sequence and explicit validity indicators.

## Text S3. Preprocessing and training settings

For CCMT and CCMT-WB, preprocessing is fitted once per path, only on the records of its training sites, and all training stages of the path share it. Missing-value means and category vocabularies come from these records, and the 32 base numeric variables are standardized on them. The base variables are the tabular numeric inputs other than the soil attributes, climate normals, rainfall totals and predicted SM. Yeo–Johnson power transforms are then fitted to the SAR, optical–thermal and predicted-SM groups, robust median and interquartile-range scaling to the timing variables and a normal-target quantile transform to the static numeric inputs [89], [90]. At 50 cm the predicted 20 cm value joins the predicted-SM group. The patch-channel PLE knots (Section III-C of the main article) are fitted on the same training records. Constant training columns map to zero and unseen categories to a reserved zero embedding. The selected checkpoint retains its fitted preprocessing transforms without a subsequent refit.

Training uses AdamW [91], learning rate $2 \times 10^{-4}$, weight decay 0.02, batch size 1,024, gradient-norm clipping at 1.0 and at most 150 epochs. A ten-epoch warm-up increases the learning rate from $2 \times 10^{-5}$ to $2 \times 10^{-4}$, followed by cosine decay [92] toward $2 \times 10^{-5}$. The second training stage uses a fresh optimizer with the same settings and the restarted learning-rate schedule.

The complete objective adds a change loss, scaled by $\lambda k$, to the level loss in (3) of the main article. Each pair contains consecutive observations of one station separated by more than zero and at most 14 days. The change loss is the group-weighted mean squared difference between predicted and observed changes. The factor $k$ is the ratio of weighted label variance to weighted change variance, computed from the path’s training records and pairs. A batch of 512 pairs contributes gradients through both predictions in each optimizer step. This pair pass disables dropout and image augmentation but retains gradient calculation. The change-loss coefficient is fixed at $\lambda = 0.3$ at all three depths. It was chosen in a 5 cm pilot on two backbone fits that compared $\lambda = 0$, 0.1 and 0.3: on the stopping sites, the mean RMSE was 0.0761, 0.0750 and 0.0745 $m^3/m^3$ and the mean change correlation 0.443, 0.508 and 0.536, so $\lambda = 0.3$ gave both the lowest RMSE and the highest change correlation. The coefficient is not reselected using the OOF or test results of the final models.

Each site group contributes equal total weight, and records within a group have equal weight. Site groups are defined with the data: each is a single site, except for seven groups at 5 cm, three at 20 cm and two at 50 cm that combine two to seven nearby sites (at most 9.5 km apart), such as the seven profiles at Hohes Holz. The training set comprises 1,303, 847 and 483 site groups at 5, 20 and 50 cm, which lie in 847, 694 and 419 10-km clusters; the clusters define the site roles (Section II-C of the main article) but not the weights. Early stopping monitors group-balanced level RMSE on stopping sites from epoch 10 onward, with patience 20. We use weight-space averaging [93] over a stopping-based window. Let $b$ denote the best epoch. In both training stages, end-of-epoch weights are averaged from $\max(10, b - 10)$ to the last trained epoch. The best-epoch and averaged-weight states are compared using stopping-site level RMSE, with a tie retaining the best-epoch state.

## Text S4. Diagnostic metrics

Four further analyses use the same records. First, accuracy is reported by the WorldCover class of the site, for the classes with at least ten sites in both cohorts, and by thirds of the Landsat NDVI of the record, with limits fixed from the training-set OOF records of each depth and reused on the test set. Second, the squared error of each method is separated into the part due to the mean error of each station and the remainder: the station-offset RMS is the root mean square, over records, of the mean error of the record’s station, so that $RMSE^2$ equals the sum of the squared within-station RMSE and the squared station-offset RMS. Third, spatial skill is measured on site means, for the sites with at least ten records: the correlation between the site means of the estimates and those of the observations is computed across sites, across the means of the 10-km clusters (Section II-C of the main article) and within clusters, the last from the deviations of the site means from their cluster mean in the clusters with at least five sites. The intervals of these correlations are obtained by resampling clusters and, for the within-cluster correlation, by resampling the sites of each cluster. Fourth, two measures of uncertainty are evaluated for CCMT-WB: the standard deviation of the 25 models at a record, and an empirical prediction interval of constant width, calibrated on out-of-fold absolute residuals. For a nominal level $1 - \alpha$, the half-width of this interval is the $\lceil (n + 1)(1 - \alpha) \rceil$-th smallest absolute OOF error among the $n$ training-set OOF records of the depth, the quantile rule of split-conformal prediction [100], [101]. The half-widths are fixed from the training-set OOF records alone, and their coverage, the percentage of observations that lie within the interval, is computed on the test set. Because the residuals come from cross-fitted models and records are clustered within sites, the finite-sample coverage guarantee of split-conformal prediction does not apply, and coverage is reported as an empirical result with site-bootstrap intervals.

## Text S5. Accuracy at the dry and wet ends

Table S1 extends Table IV of the main article with the ubRMSE and bias at the dry and wet ends of the observed range.

**Table S1.** RMSE, ubRMSE and bias at the dry and wet ends of the observed range.

| Depth (cm) | Model | Dry end | | | Wet end | | |
| --- | --- | --- | --- | --- | --- | --- | --- |
| | | **RMSE** | **ubRMSE** | **Bias** | **RMSE** | **ubRMSE** | **Bias** |
| **Training-set OOF records** | | | | | | | |
| 5 | CCMT | 0.0803 | 0.0377 | +0.0709 | 0.1214 | 0.0672 | −0.1011 |
| | **CCMT-WB** | **0.0789** | **0.0384** | **+0.0689** | **0.1206** | **0.0679** | **−0.0997** |
| | Random Forest (100 trees) | 0.0846 | 0.0381 | +0.0755 | 0.1271 | 0.0623 | −0.1108 |
| | XGBoost | 0.0841 | 0.0380 | +0.0750 | 0.1218 | 0.0632 | −0.1041 |
| 20 | CCMT | 0.1028 | 0.0520 | +0.0886 | 0.1422 | 0.0598 | −0.1290 |
| | **CCMT-WB** | **0.1003** | **0.0527** | **+0.0854** | **0.1421** | **0.0619** | **−0.1279** |
| | Random Forest (100 trees) | 0.1076 | 0.0446 | +0.0979 | 0.1316 | 0.0591 | −0.1176 |
| | XGBoost | 0.1059 | 0.0453 | +0.0958 | 0.1336 | 0.0580 | −0.1204 |
| 50 | CCMT | 0.1301 | 0.0563 | +0.1172 | 0.1442 | 0.0657 | −0.1284 |
| | **CCMT-WB** | **0.1234** | **0.0524** | **+0.1117** | **0.1457** | **0.0684** | **−0.1287** |
| | Random Forest (100 trees) | 0.1343 | 0.0548 | +0.1227 | 0.1423 | 0.0650 | −0.1266 |
| | XGBoost | 0.1342 | 0.0523 | +0.1236 | 0.1441 | 0.0617 | −0.1302 |
| **Test records** | | | | | | | |
| 5 | CCMT | 0.0755 | 0.0371 | +0.0657 | 0.1560 | 0.1006 | −0.1192 |
| | **CCMT-WB** | **0.0735** | **0.0383** | **+0.0628** | **0.1578** | **0.1027** | **−0.1198** |
| | Random Forest (100 trees) | 0.0776 | 0.0375 | +0.0680 | 0.1640 | 0.0988 | −0.1308 |
| | XGBoost | 0.0779 | 0.0385 | +0.0677 | 0.1640 | 0.1015 | −0.1288 |
| 20 | CCMT | 0.1008 | 0.0421 | +0.0916 | 0.2021 | 0.1099 | −0.1695 |
| | **CCMT-WB** | **0.0998** | **0.0416** | **+0.0907** | **0.2015** | **0.1087** | **−0.1697** |
| | Random Forest (100 trees) | 0.1110 | 0.0395 | +0.1037 | 0.2101 | 0.1161 | −0.1751 |
| | XGBoost | 0.1074 | 0.0376 | +0.1006 | 0.2101 | 0.1165 | −0.1748 |
| 50 | CCMT | 0.1375 | 0.0490 | +0.1285 | 0.1870 | 0.0924 | −0.1626 |
| | **CCMT-WB** | **0.1353** | **0.0501** | **+0.1257** | **0.1847** | **0.0930** | **−0.1596** |
| | Random Forest (100 trees) | 0.1408 | 0.0443 | +0.1336 | 0.1843 | 0.0980 | −0.1561 |
| | XGBoost | 0.1457 | 0.0402 | +0.1401 | 0.1814 | 0.0910 | −0.1569 |

RMSE, ubRMSE and bias (Section IV-C of the main article) are in $m^3/m^3$, on the records of Table III of the main article. The dry end comprises records with observations at or below the 10th percentile, and the wet end those at or above the 90th percentile, of the training-set OOF observations of each depth (0.043 and 0.328, 0.080 and 0.386, and 0.077 and 0.394 $m^3/m^3$ at 5, 20 and 50 cm). Bold rows identify CCMT-WB.

## Text S6. Accuracy by climate

Table S2 compares CCMT-WB with the tree baselines by climate. On the test sites, CCMT-WB has the lowest RMSE of the three methods in 11 of the 13 climate groups across the three depths. The tree baselines are more accurate on the test sites only in the arid steppe (BS) at 5 cm (0.0605 and 0.0601 against 0.0618 $m^3/m^3$ for RF and XGBoost) and, for XGBoost, in the temperate humid climates (Cw/Cf) at 20 cm (0.0820 against 0.0834 $m^3/m^3$). The largest test differences in favor of CCMT-WB occur at 20 cm in the tropical group (A; 0.0417 against 0.0494 and 0.0488 $m^3/m^3$, from 486 records at 31 sites) and the cold humid group (Dw/Df; 0.1133 against 0.1198 $m^3/m^3$ for both tree baselines), followed by the temperate dry-summer group (Cs) at 5 cm and the arid steppe at 20 cm (0.0030 $m^3/m^3$ below the better tree baseline in each). On the training-set OOF sites, at least one tree baseline is more accurate than CCMT-WB at 5 cm in four of the five climate groups (all except the arid steppe, by 0.0003 to 0.0010 $m^3/m^3$), at 20 cm in the cold humid and temperate humid groups, and at 50 cm in the arid steppe. As at the wet sites, the cold humid group at 20 cm favors the tree baselines on the OOF sites (0.0850 and 0.0852 against 0.0933 $m^3/m^3$) and CCMT-WB on the test sites. CCMT-WB has a lower RMSE than both tree baselines on both site sets at 20 cm in the tropical, arid steppe and temperate dry-summer groups, and at 50 cm in the cold humid and temperate humid groups, where the test margins are small (0.0004 and 0.0001 $m^3/m^3$). XGBoost has a lower RMSE than CCMT-WB on both site sets only in the temperate humid group at 20 cm. CCMT-WB therefore holds its clearest advantage over the tree baselines at 20 cm in the tropical climate and the water-limited climates (arid steppe and dry-summer temperate), whereas the tree baselines are most competitive at 5 cm on the OOF sites and in the temperate humid climates at 20 cm.

**Table S2.** RMSE, ubRMSE and bias of CCMT-WB and the tree baselines by Köppen–Geiger climate group.

| Depth (cm) | Climate group | Sites (OOF / test) | OOF records | | | Test records | | |
|---|---|---|---|---|---|---|---|---|
| | | | **CCMT-WB** | **RF** | **XGBoost** | **CCMT-WB** | **RF** | **XGBoost** |
| **RMSE** | | | | | | | | |
| 5 | Arid desert (BW) | 95 / 12 | 0.0475 | **0.0471** | 0.0483 | **0.0417** | 0.0419 | 0.0425 |
| | Arid steppe (BS) | 338 / 99 | **0.0703** | 0.0712 | 0.0710 | 0.0618 | 0.0605 | **0.0601** |
| | Temperate dry summer (Cs) | 149 / 17 | 0.0742 | **0.0732** | 0.0744 | **0.0702** | 0.0749 | 0.0732 |
| | Temperate humid (Cw/Cf) | 269 / 67 | 0.0790 | 0.0795 | **0.0782** | **0.0781** | 0.0788 | 0.0794 |
| | Cold humid (Dw/Df) | 421 / 106 | 0.0764 | 0.0779 | **0.0761** | **0.1082** | 0.1089 | 0.1109 |
| 20 | Tropical (A) | 101 / 31 | **0.0571** | 0.0578 | 0.0589 | **0.0417** | 0.0494 | 0.0488 |
| | Arid steppe (BS) | 288 / 57 | **0.0674** | 0.0704 | 0.0707 | **0.0736** | 0.0768 | 0.0766 |
| | Temperate dry summer (Cs) | 38 / 10 | **0.0787** | 0.0819 | 0.0826 | **0.0656** | 0.0679 | 0.0668 |
| | Temperate humid (Cw/Cf) | 122 / 33 | 0.0879 | 0.0875 | **0.0873** | 0.0834 | 0.0839 | **0.0820** |
| | Cold humid (Dw/Df) | 246 / 60 | 0.0933 | **0.0850** | 0.0852 | **0.1133** | 0.1198 | 0.1198 |
| 50 | Arid steppe (BS) | 180 / 37 | 0.0849 | **0.0840** | 0.0845 | **0.0962** | 0.0987 | 0.0975 |
| | Temperate humid (Cw/Cf) | 89 / 20 | **0.1005** | 0.1055 | 0.1026 | **0.0912** | 0.0924 | 0.0913 |
| | Cold humid (Dw/Df) | 183 / 37 | **0.0852** | 0.0875 | 0.0875 | **0.1019** | 0.1025 | 0.1023 |
| **ubRMSE** | | | | | | | | |
| 5 | Arid desert (BW) | 95 / 12 | 0.0446 | 0.0443 | 0.0444 | 0.0377 | 0.0405 | 0.0402 |
| | Arid steppe (BS) | 338 / 99 | 0.0703 | 0.0708 | 0.0707 | 0.0618 | 0.0605 | 0.0600 |
| | Temperate dry summer (Cs) | 149 / 17 | 0.0738 | 0.0731 | 0.0744 | 0.0701 | 0.0742 | 0.0726 |
| | Temperate humid (Cw/Cf) | 269 / 67 | 0.0790 | 0.0795 | 0.0782 | 0.0769 | 0.0777 | 0.0783 |
| | Cold humid (Dw/Df) | 421 / 106 | 0.0763 | 0.0779 | 0.0759 | 0.1078 | 0.1082 | 0.1104 |
| 20 | Tropical (A) | 101 / 31 | 0.0571 | 0.0577 | 0.0587 | 0.0417 | 0.0479 | 0.0475 |
| | Arid steppe (BS) | 288 / 57 | 0.0671 | 0.0704 | 0.0707 | 0.0727 | 0.0732 | 0.0740 |
| | Temperate dry summer (Cs) | 38 / 10 | 0.0786 | 0.0815 | 0.0823 | 0.0629 | 0.0647 | 0.0644 |
| | Temperate humid (Cw/Cf) | 122 / 33 | 0.0878 | 0.0874 | 0.0873 | 0.0761 | 0.0751 | 0.0746 |
| | Cold humid (Dw/Df) | 246 / 60 | 0.0870 | 0.0834 | 0.0833 | 0.1109 | 0.1170 | 0.1173 |
| 50 | Arid steppe (BS) | 180 / 37 | 0.0844 | 0.0840 | 0.0844 | 0.0962 | 0.0982 | 0.0969 |
| | Temperate humid (Cw/Cf) | 89 / 20 | 0.0995 | 0.1041 | 0.1016 | 0.0822 | 0.0798 | 0.0790 |
| | Cold humid (Dw/Df) | 183 / 37 | 0.0850 | 0.0875 | 0.0874 | 0.1019 | 0.1023 | 0.1020 |
| **Bias** | | | | | | | | |
| 5 | Arid desert (BW) | 95 / 12 | +0.0165 | +0.0158 | +0.0190 | +0.0177 | +0.0108 | +0.0139 |
| | Arid steppe (BS) | 338 / 99 | +0.0031 | +0.0070 | +0.0070 | +0.0022 | +0.0011 | +0.0031 |
| | Temperate dry summer (Cs) | 149 / 17 | +0.0068 | −0.0027 | +0.0008 | +0.0035 | +0.0101 | +0.0094 |
| | Temperate humid (Cw/Cf) | 269 / 67 | +0.0006 | −0.0009 | −0.0005 | +0.0132 | +0.0133 | +0.0132 |
| | Cold humid (Dw/Df) | 421 / 106 | +0.0030 | +0.0002 | +0.0040 | −0.0091 | −0.0126 | −0.0112 |
| 20 | Tropical (A) | 101 / 31 | −0.0004 | +0.0027 | +0.0040 | +0.0019 | +0.0121 | +0.0114 |
| | Arid steppe (BS) | 288 / 57 | −0.0065 | +0.0017 | −0.0013 | +0.0114 | +0.0232 | +0.0199 |
| | Temperate dry summer (Cs) | 38 / 10 | +0.0048 | +0.0085 | +0.0067 | +0.0185 | +0.0203 | +0.0177 |
| | Temperate humid (Cw/Cf) | 122 / 33 | −0.0034 | +0.0019 | +0.0006 | +0.0341 | +0.0374 | +0.0340 |
| | Cold humid (Dw/Df) | 246 / 60 | −0.0336 | −0.0165 | −0.0180 | −0.0231 | −0.0257 | −0.0243 |
| 50 | Arid steppe (BS) | 180 / 37 | −0.0093 | +0.0002 | +0.0040 | −0.0014 | +0.0101 | +0.0104 |
| | Temperate humid (Cw/Cf) | 89 / 20 | +0.0142 | +0.0169 | +0.0142 | +0.0394 | +0.0466 | +0.0459 |
| | Cold humid (Dw/Df) | 183 / 37 | −0.0062 | +0.0022 | −0.0021 | +0.0008 | +0.0050 | +0.0076 |

RMSE, ubRMSE and bias (Section IV-C of the main article) in $m^3/m^3$ on the training-set OOF records and the test records of each climate group [97]; groups with at least ten sites in both cohorts are listed. In the RMSE panel, the lowest of the three RMSEs on each site set is in bold.

# Text S7. Accuracy by land cover and vegetation

Table S3 reports the accuracy by land-cover class. Grassland is the largest class (735 OOF and 190 test sites at 5 cm); tree cover, shrubland, cropland and bare or sparsely vegetated land also have at least ten sites in both cohorts at 5 cm, and only grassland and cropland do at 50 cm. The comparison among the methods depends on the class and on the site set. On the test sites, CCMT-WB has the lowest RMSE of the three methods in grassland at all three depths, significantly lower than XGBoost at 5 cm (−0.0021 $m^3/m^3$ [−0.0039, −0.0005]) and than RF at 20 cm (−0.0040 $m^3/m^3$ [−0.0074, −0.0007]), and in tree cover and bare or sparsely vegetated land at 20 cm. The better tree baseline has a lower test RMSE than CCMT-WB in cropland at all three depths (by 0.0017, 0.0073 and 0.0032 $m^3/m^3$ at 5, 20 and 50 cm; no interval excludes zero), in tree cover and shrubland at 5 cm (by 0.0013 and 0.0004 $m^3/m^3$) and in bare or sparsely vegetated land at 5 cm, where RF is significantly more accurate (0.0706 against 0.0759 $m^3/m^3$, 14 sites). On the OOF sites the result in cropland is reversed at 5 and 50 cm: CCMT-WB is significantly more accurate than RF and XGBoost at 5 cm (0.0770 against 0.0804 and 0.0794 $m^3/m^3$) and than RF at 50 cm (0.0939 against 0.1014 $m^3/m^3$), whereas XGBoost is significantly more accurate than CCMT-WB in tree cover at 5 cm (0.0807 against 0.0852 $m^3/m^3$). No land-cover class favors the same method significantly on both site sets. The bias is positive for all three methods at the test sites with tree cover (+0.030 to +0.032 $m^3/m^3$ at 5 cm and +0.057 to +0.062 $m^3/m^3$ at 20 cm) and with bare or sparse vegetation (+0.036 to +0.040 $m^3/m^3$ and +0.052 to +0.067 $m^3/m^3$).

Table S4 reports the accuracy by the NDVI of the record. The pooled error increases with NDVI for all three methods: at 5 cm the RMSE of CCMT-WB rises from 0.0662 $m^3/m^3$ in the lowest third to 0.0808 $m^3/m^3$ in the highest third on the OOF records and from 0.0591 to 0.1004 $m^3/m^3$ on the test records, and at 20 cm from 0.0771 to 0.0914 $m^3/m^3$ and from 0.0712 to 0.1046 $m^3/m^3$. This increase reflects the moisture regime as well as the canopy: the records of the highest third are wetter (mean observed SM 0.208 against 0.130 $m^3/m^3$ in the lowest third on the 5 cm OOF records) and, on the test records, more variable (standard deviation 0.117 against 0.089 $m^3/m^3$). The within-station correlation, which does not depend on the mean SM of a station, changes less. At 5 cm it is 0.76, 0.75 and 0.72 in the three thirds on the test records and 0.71, 0.74 and 0.71 on the OOF records; at 20 cm it is highest in the middle third on both sets; and at 50 cm it increases with NDVI (0.60, 0.65 and 0.67 on the test records). The contribution of the soil to C-band backscatter decreases under a well-developed canopy [17]. Here the within-station correlation of the highest third is lower than that of the lowest third by 0.04 at 5 cm on the test records and by 0.02 or less at 5 cm on the OOF records and at 20 cm, and the tree baselines show the same dependence on NDVI as CCMT-WB. On the test records, CCMT-WB has the lowest RMSE of the three methods in eight of the nine combinations of depth and NDVI third; it is significantly more accurate than XGBoost in the highest third at 5 cm (−0.0022 $m^3/m^3$ [−0.0041, −0.0003]) and than both tree baselines in the lowest third at 20 cm (−0.0069 $m^3/m^3$ [−0.0131, −0.0009] and −0.0050 $m^3/m^3$ [−0.0093, −0.0007]). On the OOF records it is significantly more accurate than both tree baselines in the lowest and middle thirds at 5 cm (by 0.0012 to 0.0017 $m^3/m^3$) and significantly less accurate than XGBoost in the highest third at 5 cm (+0.0025 $m^3/m^3$ [+0.0005, +0.0045]) and than both tree baselines in the highest third at 20 cm (+0.0057 $m^3/m^3$ [+0.0017, +0.0095] and +0.0060 $m^3/m^3$ [+0.0021, +0.0099]).

**Table S3.** RMSE, ubRMSE, bias and within-station correlation of CCMT-WB and the tree baselines by land-cover class.

| Depth (cm) | Land cover | Sites (OOF / test) | OOF records | | | Test records | | |
|---|---|---|---|---|---|---|---|---|
| | | | **CCMT-WB** | **RF** | **XGBoost** | **CCMT-WB** | **RF** | **XGBoost** |
| **(a) RMSE** | | | | | | | | |
| 5 | Tree cover | 174 / 31 | 0.0852 | 0.0829 | **0.0807** | 0.0708 | 0.0705 | **0.0695** |
| | Shrubland | 51 / 23 | 0.0615 | **0.0614** | 0.0616 | 0.0524 | 0.0534 | **0.0520** |
| | Grassland | 735 / 190 | 0.0724 | 0.0725 | **0.0721** | **0.0853** | 0.0865 | 0.0874 |
| | Cropland | 254 / 49 | **0.0770** | 0.0804 | 0.0794 | 0.0712 | **0.0695** | **0.0695** |
| | Bare / sparse vegetation | 67 / 14 | **0.0443** | 0.0451 | 0.0467 | 0.0759 | **0.0706** | 0.0719 |
| 20 | Tree cover | 68 / 12 | 0.0930 | **0.0891** | 0.0892 | **0.0814** | 0.0854 | 0.0849 |
| | Grassland | 552 / 147 | 0.0830 | **0.0821** | 0.0825 | **0.0831** | 0.0871 | 0.0859 |
| | Cropland | 132 / 18 | 0.0864 | 0.0798 | **0.0796** | 0.0912 | **0.0839** | 0.0857 |
| | Bare / sparse vegetation | 32 / 11 | 0.0707 | 0.0744 | **0.0677** | **0.0836** | 0.0999 | 0.0939 |
| 50 | Grassland | 347 / 81 | 0.0956 | 0.0950 | **0.0947** | **0.0982** | 0.0996 | 0.0983 |
| | Cropland | 83 / 12 | **0.0939** | 0.1014 | 0.0961 | 0.1114 | **0.1082** | 0.1099 |
| **(b) ubRMSE** | | | | | | | | |
| 5 | Tree cover | 174 / 31 | 0.0851 | 0.0828 | 0.0804 | 0.0643 | 0.0630 | 0.0623 |
| | Shrubland | 51 / 23 | 0.0611 | 0.0610 | 0.0615 | 0.0523 | 0.0529 | 0.0517 |
| | Grassland | 735 / 190 | 0.0722 | 0.0725 | 0.0720 | 0.0853 | 0.0864 | 0.0874 |
| | Cropland | 254 / 49 | 0.0770 | 0.0804 | 0.0793 | 0.0707 | 0.0690 | 0.0689 |
| | Bare / sparse vegetation | 67 / 14 | 0.0409 | 0.0413 | 0.0420 | 0.0645 | 0.0609 | 0.0608 |
| 20 | Tree cover | 68 / 12 | 0.0909 | 0.0890 | 0.0890 | 0.0578 | 0.0592 | 0.0619 |
| | Grassland | 552 / 147 | 0.0827 | 0.0821 | 0.0825 | 0.0826 | 0.0861 | 0.0852 |
| | Cropland | 132 / 18 | 0.0847 | 0.0794 | 0.0790 | 0.0878 | 0.0831 | 0.0848 |
| | Bare / sparse vegetation | 32 / 11 | 0.0683 | 0.0646 | 0.0595 | 0.0655 | 0.0744 | 0.0708 |
| 50 | Grassland | 347 / 81 | 0.0956 | 0.0949 | 0.0945 | 0.0980 | 0.0981 | 0.0968 |
| | Cropland | 83 / 12 | 0.0926 | 0.0993 | 0.0948 | 0.1114 | 0.1082 | 0.1098 |
| **(c) Bias** | | | | | | | | |
| 5 | Tree cover | 174 / 31 | +0.0042 | +0.0031 | +0.0067 | +0.0296 | +0.0316 | +0.0307 |
| | Shrubland | 51 / 23 | −0.0068 | −0.0066 | −0.0040 | −0.0032 | −0.0077 | −0.0054 |
| | Grassland | 735 / 190 | +0.0048 | +0.0027 | +0.0036 | −0.0012 | −0.0020 | −0.0009 |
| | Cropland | 254 / 49 | +0.0011 | +0.0017 | +0.0044 | +0.0087 | +0.0085 | +0.0091 |
| | Bare / sparse vegetation | 67 / 14 | +0.0171 | +0.0180 | +0.0204 | +0.0399 | +0.0358 | +0.0385 |
| 20 | Tree cover | 68 / 12 | −0.0197 | −0.0029 | −0.0058 | +0.0573 | +0.0615 | +0.0581 |
| | Grassland | 552 / 147 | −0.0072 | +0.0004 | −0.0006 | +0.0091 | +0.0130 | +0.0108 |
| | Cropland | 132 / 18 | −0.0173 | −0.0074 | −0.0100 | −0.0248 | −0.0115 | −0.0124 |
| | Bare / sparse vegetation | 32 / 11 | +0.0182 | +0.0369 | +0.0323 | +0.0520 | +0.0667 | +0.0616 |
| 50 | Grassland | 347 / 81 | −0.0002 | +0.0048 | +0.0059 | +0.0055 | +0.0169 | +0.0174 |
| | Cropland | 83 / 12 | +0.0154 | +0.0208 | +0.0153 | +0.0029 | +0.0040 | +0.0038 |

| Depth (cm) | Land cover | Sites (OOF / test) | OOF records | | | Test records | | |
|---|---|---|---|---|---|---|---|---|
| | | | **CCMT-WB** | **RF** | **XGBoost** | **CCMT-WB** | **RF** | **XGBoost** |
| **(d) Within-station r** | | | | | | | | |
| 5 | Tree cover | 174 / 31 | 0.6741 | 0.6956 | 0.6983 | 0.7649 | 0.7621 | 0.7683 |
| | Shrubland | 51 / 23 | 0.7193 | 0.7052 | 0.7056 | 0.8198 | 0.8164 | 0.8222 |
| | Grassland | 735 / 190 | 0.7680 | 0.7688 | 0.7706 | 0.7563 | 0.7575 | 0.7612 |
| | Cropland | 254 / 49 | 0.7007 | 0.6929 | 0.6969 | 0.7164 | 0.7304 | 0.7315 |
| | Bare / sparse vegetation | 67 / 14 | 0.7132 | 0.7069 | 0.7101 | 0.6463 | 0.6957 | 0.6871 |
| 20 | Tree cover | 68 / 12 | 0.6494 | 0.6794 | 0.6646 | 0.8796 | 0.8712 | 0.8749 |
| | Grassland | 552 / 147 | 0.7170 | 0.7044 | 0.7041 | 0.7003 | 0.7114 | 0.7154 |
| | Cropland | 132 / 18 | 0.6116 | 0.6157 | 0.6257 | 0.7418 | 0.7265 | 0.7269 |
| | Bare / sparse vegetation | 32 / 11 | 0.5283 | 0.5246 | 0.5118 | 0.5061 | 0.5954 | 0.5946 |
| 50 | Grassland | 347 / 81 | 0.5984 | 0.5923 | 0.5924 | 0.6205 | 0.6073 | 0.6064 |
| | Cropland | 83 / 12 | 0.5938 | 0.5711 | 0.5863 | 0.6680 | 0.6373 | 0.6294 |

RMSE, ubRMSE and bias are in $m^3/m^3$, on the training-set OOF records and the test records of the sites of each WorldCover v200 class [74]; classes with at least ten sites in both cohorts are listed. The within-station correlation is computed on the records of the class (Section IV-C of the main article). In panel (a), the lowest of the three RMSEs on each site set is in bold.

**Table S4.** RMSE, ubRMSE, bias and within-station correlation of CCMT-WB and the tree baselines by the NDVI of the record.

| Depth (cm) | NDVI of the record | Records (OOF / test) | OOF records | | | Test records | | |
|---|---|---|---|---|---|---|---|---|
| | | | **CCMT-WB** | **RF** | **XGBoost** | **CCMT-WB** | **RF** | **XGBoost** |
| **(a) RMSE** | | | | | | | | |
| 5 | NDVI < 0.31 | 71,836 / 16,398 | **0.0662** | 0.0679 | 0.0676 | 0.0591 | 0.0592 | **0.0589** |
| | 0.31 to 0.56 | 71,831 / 15,864 | **0.0736** | 0.0749 | 0.0747 | **0.0700** | 0.0705 | 0.0701 |
| | NDVI > 0.56 | 71,842 / 16,071 | 0.0808 | 0.0801 | **0.0783** | **0.1004** | 0.1010 | 0.1026 |
| 20 | NDVI < 0.37 | 45,030 / 10,742 | **0.0771** | 0.0777 | 0.0778 | **0.0712** | 0.0781 | 0.0762 |
| | 0.37 to 0.59 | 45,026 / 10,387 | 0.0876 | **0.0861** | 0.0865 | **0.0754** | 0.0771 | 0.0758 |
| | NDVI > 0.59 | 45,035 / 7,856 | 0.0914 | 0.0857 | **0.0854** | **0.1046** | 0.1081 | 0.1076 |
| 50 | NDVI < 0.35 | 24,809 / 6,620 | 0.0914 | **0.0893** | 0.0894 | **0.0942** | 0.0976 | 0.0957 |
| | 0.35 to 0.55 | 24,809 / 5,517 | **0.0954** | 0.0973 | 0.0966 | **0.0895** | 0.0909 | 0.0919 |
| | NDVI > 0.55 | 24,811 / 5,079 | **0.0931** | 0.0963 | 0.0936 | **0.1096** | 0.1130 | 0.1139 |
| **(b) ubRMSE** | | | | | | | | |
| 5 | NDVI < 0.31 | 71,836 / 16,398 | 0.0661 | 0.0677 | 0.0673 | 0.0590 | 0.0590 | 0.0588 |
| | 0.31 to 0.56 | 71,831 / 15,864 | 0.0734 | 0.0747 | 0.0745 | 0.0688 | 0.0693 | 0.0688 |
| | NDVI > 0.56 | 71,842 / 16,071 | 0.0808 | 0.0801 | 0.0783 | 0.1004 | 0.1009 | 0.1026 |
| 20 | NDVI < 0.37 | 45,030 / 10,742 | 0.0770 | 0.0776 | 0.0778 | 0.0706 | 0.0751 | 0.0740 |
| | 0.37 to 0.59 | 45,026 / 10,387 | 0.0872 | 0.0860 | 0.0864 | 0.0711 | 0.0728 | 0.0721 |
| | NDVI > 0.59 | 45,035 / 7,856 | 0.0888 | 0.0855 | 0.0851 | 0.1043 | 0.1076 | 0.1072 |
| 50 | NDVI < 0.35 | 24,809 / 6,620 | 0.0913 | 0.0892 | 0.0891 | 0.0939 | 0.0971 | 0.0953 |
| | 0.35 to 0.55 | 24,809 / 5,517 | 0.0954 | 0.0971 | 0.0965 | 0.0872 | 0.0867 | 0.0869 |
| | NDVI > 0.55 | 24,811 / 5,079 | 0.0930 | 0.0957 | 0.0933 | 0.1049 | 0.1066 | 0.1064 |
| **(c) Bias** | | | | | | | | |
| 5 | NDVI < 0.31 | 71,836 / 16,398 | +0.0050 | +0.0059 | +0.0068 | −0.0024 | −0.0049 | −0.0023 |
| | 0.31 to 0.56 | 71,831 / 15,864 | +0.0053 | +0.0047 | +0.0060 | +0.0131 | +0.0131 | +0.0136 |
| | NDVI > 0.56 | 71,842 / 16,071 | +0.0019 | −0.0014 | +0.0013 | +0.0029 | +0.0027 | +0.0026 |
| 20 | NDVI < 0.37 | 45,030 / 10,742 | −0.0050 | +0.0043 | +0.0017 | +0.0092 | +0.0215 | +0.0181 |
| | 0.37 to 0.59 | 45,026 / 10,387 | −0.0085 | −0.0022 | −0.0041 | +0.0249 | +0.0254 | +0.0233 |
| | NDVI > 0.59 | 45,035 / 7,856 | −0.0216 | −0.0067 | −0.0074 | +0.0089 | +0.0107 | +0.0092 |
| 50 | NDVI < 0.35 | 24,809 / 6,620 | −0.0037 | +0.0049 | +0.0072 | −0.0065 | +0.0104 | +0.0092 |
| | 0.35 to 0.55 | 24,809 / 5,517 | +0.0008 | +0.0050 | +0.0045 | +0.0201 | +0.0273 | +0.0299 |
| | NDVI > 0.55 | 24,811 / 5,079 | +0.0035 | +0.0110 | +0.0075 | +0.0320 | +0.0375 | +0.0406 |

| Depth (cm) | NDVI of the record | Records (OOF / test) | OOF records | | | Test records | | |
|---|---|---|---|---|---|---|---|---|
| | | | **CCMT-WB** | **RF** | **XGBoost** | **CCMT-WB** | **RF** | **XGBoost** |
| **(d) Within-station r** | | | | | | | | |
| 5 | NDVI < 0.31 | 71,836 / 16,398 | 0.7125 | 0.7144 | 0.7169 | 0.7599 | 0.7684 | 0.7694 |
| | 0.31 to 0.56 | 71,831 / 15,864 | 0.7441 | 0.7411 | 0.7448 | 0.7495 | 0.7523 | 0.7558 |
| | NDVI > 0.56 | 71,842 / 16,071 | 0.7087 | 0.7095 | 0.7110 | 0.7178 | 0.7072 | 0.7169 |
| 20 | NDVI < 0.37 | 45,030 / 10,742 | 0.6458 | 0.6378 | 0.6328 | 0.6854 | 0.7069 | 0.7037 |
| | 0.37 to 0.59 | 45,026 / 10,387 | 0.6887 | 0.6781 | 0.6791 | 0.7348 | 0.7304 | 0.7326 |
| | NDVI > 0.59 | 45,035 / 7,856 | 0.6291 | 0.6342 | 0.6366 | 0.6765 | 0.6947 | 0.6980 |
| 50 | NDVI < 0.35 | 24,809 / 6,620 | 0.5282 | 0.5413 | 0.5270 | 0.6019 | 0.5771 | 0.5876 |
| | 0.35 to 0.55 | 24,809 / 5,517 | 0.6119 | 0.5960 | 0.5941 | 0.6469 | 0.6396 | 0.6280 |
| | NDVI > 0.55 | 24,811 / 5,079 | 0.6105 | 0.5761 | 0.5891 | 0.6711 | 0.6562 | 0.6465 |

RMSE, ubRMSE and bias are in $m^3/m^3$. The records are divided into thirds of the Landsat NDVI of the training-set OOF records of each depth (limits 0.314 and 0.555 at 5 cm, 0.369 and 0.594 at 20 cm, and 0.345 and 0.547 at 50 cm); the same limits are used on the test records. Records without a valid NDVI are not included (177 OOF and 36 test records at 5 cm, 233 and 19 at 20 cm, and 57 and 10 at 50 cm). The within-station correlation is computed on the records of each third. In panel (a), the lowest of the three RMSEs on each record set is in bold.

## Text S8. Station offsets and spatial skill within clusters

Table S5 separates the squared error into the part due to station offsets and the within-station part. Station offsets account for more than half of the squared error of every method: for CCMT-WB, 57%, 72% and 75% on the OOF records at 5, 20 and 50 cm and 64%, 70% and 76% on the test records. The within-station RMSE is nearly the same at the three depths and for the four methods (0.045 to 0.050 $m^3/m^3$; 0.0471, 0.0456 and 0.0479 $m^3/m^3$ for CCMT-WB on the test records), whereas the station-offset RMS of CCMT-WB on the test records rises from 0.0628 $m^3/m^3$ at 5 cm to 0.0693 $m^3/m^3$ at 20 cm and 0.0850 $m^3/m^3$ at 50 cm. The loss of accuracy with depth is therefore a growth of the station offsets. The higher RMSE of the 5 cm test records relative to the OOF records also lies in the offsets (0.0628 against 0.0559 $m^3/m^3$, with within-station RMSEs of 0.0471 and 0.0481 $m^3/m^3$). The offsets are largely common to the methods: across stations, the mean errors of CCMT-WB are correlated with those of RF and XGBoost at 0.94 to 0.98 and with those of CCMT at 0.99 or more. Within a depth and record set, the methods differ by at most 0.0016 $m^3/m^3$ in within-station RMSE and by at most 0.0047 $m^3/m^3$ in station-offset RMS. The significant advantage of CCMT-WB over RF on the 20 cm test records (Section V-A of the main article) lies in the offsets (station-offset RMS −0.0047 $m^3/m^3$ [−0.0083, −0.0011]; within-station RMSE −0.0001 $m^3/m^3$ [−0.0008, +0.0007]); on the 20 cm OOF records the station-offset RMS of RF and XGBoost is smaller than that of CCMT-WB by 0.0029 and 0.0028 $m^3/m^3$, with intervals whose lower limits are at zero ([−0.0001, +0.0057] and [+0.0000, +0.0055]). In within-station RMSE, CCMT-WB is significantly lower than both tree baselines on the 50 cm OOF records (by 0.0010 $m^3/m^3$ in each case) and than XGBoost on the 50 cm test records (−0.0016 $m^3/m^3$ [−0.0028, −0.0004]), and XGBoost is significantly lower than CCMT-WB at 5 cm (by 0.0003 $m^3/m^3$ on the OOF records and 0.0005 $m^3/m^3$ on the test records). CCMT-WB is significantly lower than CCMT on the test records at all three depths (by 0.0005, 0.0004 and 0.0008 $m^3/m^3$); this difference combines the second training stage and the branch (Section V-B of the main article).

**Table S5.** Composition of the error: within-station RMSE and station-offset RMS.

| Depth (cm) | Model | RMSE | ubRMSE | Bias | Within-station RMSE | Station-offset RMS | Offset share of squared error (%) |
|---|---|---|---|---|---|---|---|
| **Training-set OOF records** | | | | | | | |
| 5 | CCMT | 0.0743 | 0.0741 | +0.0054 | 0.0485 | 0.0564 | 57 [55, 60] |
| | **CCMT-WB** | **0.0738** | **0.0737** | **+0.0041** | **0.0481** | **0.0559** | **57 [54, 60]** |
| | Random Forest (100 trees) | 0.0745 | 0.0744 | +0.0030 | 0.0482 | 0.0568 | 58 [55, 61] |
| | XGBoost | 0.0737 | 0.0735 | +0.0047 | 0.0478 | 0.0561 | 58 [55, 61] |
| 20 | CCMT | 0.0861 | 0.0857 | −0.0084 | 0.0452 | 0.0733 | 72 [68, 76] |
| | **CCMT-WB** | **0.0856** | **0.0848** | **−0.0117** | **0.0452** | **0.0727** | **72 [68, 76]** |
| | Random Forest (100 trees) | 0.0832 | 0.0832 | −0.0015 | 0.0453 | 0.0698 | 70 [66, 74] |
| | XGBoost | 0.0833 | 0.0832 | −0.0032 | 0.0453 | 0.0699 | 70 [66, 74] |
| 50 | CCMT | 0.0942 | 0.0941 | +0.0031 | 0.0467 | 0.0818 | 75 [71, 79] |
| | **CCMT-WB** | **0.0933** | **0.0933** | **+0.0002** | **0.0464** | **0.0809** | **75 [71, 79]** |
| | Random Forest (100 trees) | 0.0943 | 0.0941 | +0.0070 | 0.0474 | 0.0815 | 75 [70, 79] |
| | XGBoost | 0.0933 | 0.0930 | +0.0064 | 0.0475 | 0.0803 | 74 [70, 78] |
| **Test records** | | | | | | | |
| 5 | CCMT | 0.0787 | 0.0784 | +0.0066 | 0.0475 | 0.0628 | 64 [58, 69] |
| | **CCMT-WB** | **0.0784** | **0.0783** | **+0.0045** | **0.0471** | **0.0628** | **64 [58, 69]** |
| | Random Forest (100 trees) | 0.0788 | 0.0788 | +0.0036 | 0.0469 | 0.0633 | 65 [59, 70] |
| | XGBoost | 0.0793 | 0.0792 | +0.0046 | 0.0465 | 0.0643 | 66 [60, 71] |
| 20 | CCMT | 0.0840 | 0.0826 | +0.0152 | 0.0460 | 0.0702 | 70 [64, 76] |
| | **CCMT-WB** | **0.0829** | **0.0816** | **+0.0147** | **0.0456** | **0.0693** | **70 [63, 76]** |
| | Random Forest (100 trees) | 0.0869 | 0.0846 | +0.0199 | 0.0457 | 0.0740 | 72 [66, 78] |
| | XGBoost | 0.0857 | 0.0839 | +0.0175 | 0.0456 | 0.0726 | 72 [65, 78] |
| 50 | CCMT | 0.0981 | 0.0970 | +0.0143 | 0.0487 | 0.0851 | 75 [67, 81] |
| | **CCMT-WB** | **0.0976** | **0.0966** | **+0.0133** | **0.0479** | **0.0850** | **76 [67, 82]** |
| | Random Forest (100 trees) | 0.1004 | 0.0975 | +0.0238 | 0.0491 | 0.0876 | 76 [68, 82] |
| | XGBoost | 0.1003 | 0.0971 | +0.0251 | 0.0495 | 0.0872 | 76 [68, 82] |

RMSE, ubRMSE, bias, within-station RMSE and station-offset RMS are in $m^3/m^3$, on the records of Table III of the main article. The station-offset RMS is the root mean square, over records, of the mean error of the record’s station, so that $RMSE^2$ is the sum of the squared within-station RMSE and the squared station-offset RMS; the share is the squared station-offset RMS divided by $RMSE^2$, with the 95% site-bootstrap interval in brackets (Section IV-C of the main article). Bold rows identify CCMT-WB.

Table S6 compares the site means of the CCMT-WB estimates with those of the observations. Across the means of the 10-km clusters, the correlation at 5 cm is 0.77 [0.74, 0.80] on the OOF sites and 0.72 [0.64, 0.78] on the test sites; it is 0.71 and 0.70 at 20 cm and 0.63 and 0.56 at 50 cm. The estimates therefore distinguish wetter from drier clusters. Within clusters the result differs. In the clusters with at least five sites, the correlation between the deviations of the estimated and observed site means from their cluster means is 0.27 [0.14, 0.40] on the 5 cm OOF sites (346 sites in 25 clusters) and −0.07 [−0.28, 0.11] on the 5 cm test sites (83 sites in five clusters). At 20 cm it is 0.20 [−0.02, 0.41] on the OOF sites and 0.11 [−0.52, 0.52] on the test sites (27 sites in three clusters); at 50 cm it is −0.01 [−0.33, 0.37] on the OOF sites, and no test cluster has five sites. Only the interval of the 5 cm OOF sites excludes zero. In the five test clusters at 5 cm, which span 1 to 35 km, the correlation across the sites of a cluster ranges from −0.82 to 0.32. The estimated site means also vary less within a cluster than the observed ones (ratio of standard deviations 0.33 to 0.65). RF and XGBoost give the same result: their within-cluster correlations at 5 cm are 0.27 and 0.29 on the OOF sites and −0.01 and 0.04 on the test sites. The evaluation thus gives no evidence that any of the methods reproduces, at sites not used in training, the differences in mean SM between stations of the same cluster. Part of the observed difference between neighboring stations is specific to the sensor and its installation, so the within-cluster correlation is a lower bound on the skill for real contrasts in SM.

**Table S6.** Correlation between the site means of the CCMT-WB estimates and of the observations across sites, across 10-km clusters and within clusters.

| Depth (cm) | Set | Sites / clusters | r across sites | r across cluster means | Sites / clusters with ≥ 5 sites | r within clusters | SD ratio within clusters |
|---|---|---|---|---|---|---|---|
| 5 | OOF | 1,205 / 811 | 0.74 [0.70, 0.78] | 0.77 [0.74, 0.80] | 346 / 25 | 0.27 [0.14, 0.40] | 0.37 |
| | Test | 292 / 203 | 0.52 [0.35, 0.75] | 0.72 [0.64, 0.78] | 83 / 5 | −0.07 [−0.28, 0.11] | 0.65 |
| 20 | OOF | 708 / 559 | 0.70 [0.63, 0.75] | 0.71 [0.67, 0.75] | 118 / 13 | 0.20 [−0.02, 0.41] | 0.43 |
| | Test | 167 / 137 | 0.53 [0.32, 0.77] | 0.70 [0.60, 0.79] | 27 / 3 | 0.11 [−0.52, 0.52] | 0.34 |
| 50 | OOF | 462 / 392 | 0.63 [0.55, 0.70] | 0.63 [0.56, 0.69] | 56 / 6 | −0.01 [−0.33, 0.37] | 0.33 |
| | Test | 96 / 91 | 0.47 [0.24, 0.69] | 0.56 [0.40, 0.70] | – | – | – |

Site means are taken over the records of each site with at least ten records. Within clusters: deviations of the site means from their cluster mean, in the clusters with at least five sites; SD ratio: standard deviation of the estimated deviations divided by that of the observed deviations. Brackets give 95% intervals from 4,000 resamples of the clusters and, for the within-cluster correlation, of the sites of each cluster. A dash indicates that no cluster has five sites.

## Text S9. Comparison with existing products

The estimates were also compared with the SM of ERA5-Land [7], SMAP Level-4 Version 8 [76], [77], SMAP-HydroBlocks [14] and the SMAP/Sentinel-1 Level-2 product, Version 3 [10], [99], at the test records (Table S7). On the records for which ERA5-Land and SMAP Level-4 are both available, their RMSEs are 0.1300 and 0.0907 $m^3/m^3$ at 5 cm, against 0.0781 $m^3/m^3$ for CCMT-WB; 0.1436 and 0.1160 $m^3/m^3$ at 20 cm, against 0.0838 $m^3/m^3$; and 0.1526 and 0.1241 $m^3/m^3$ at 50 cm, against 0.0950 $m^3/m^3$. ERA5-Land is wetter than the observations by 0.071 to 0.086 $m^3/m^3$. The within-station correlation of CCMT-WB is higher than that of both products at every depth (0.75, 0.71 and 0.66 at 5, 20 and 50 cm, against 0.65, 0.67 and 0.62 for ERA5-Land and 0.61, 0.61 and 0.57 for SMAP Level-4). On the 5,917 records at 119 sites of our 5 cm test set for which SMAP-HydroBlocks, ERA5-Land and SMAP Level-4 are all available, in the conterminous United States (January 2016 to December 2019), the RMSE of SMAP-HydroBlocks is 0.0728 $m^3/m^3$, against 0.0602 $m^3/m^3$ for CCMT-WB; SMAP-HydroBlocks has the lowest dry-end RMSE (0.0549 against 0.0671 $m^3/m^3$). These comparisons are not symmetric: the four methods are trained on in situ records of the same kind, whereas ERA5-Land and SMAP Level-4 are not calibrated to these sites; the merging scheme of SMAP-HydroBlocks was parameterized with in situ observations at 958 sites in the conterminous United States [14], so the test sites are not necessarily independent for that product; ERA5-Land and SMAP Level-4 represent cells of 9 to 11 km; the SMAP Level-4 root-zone layer (0–100 cm) used at 20 and 50 cm does not match the probe depths; and the four methods receive SMAP Level-4 anomalies as inputs (Section II-B of the main article), so they are not independent of that product.

The SMAP/Sentinel-1 product provides surface SM on 3 km and 1 km grids for each Sentinel-1 scene, obtained by disaggregating the SMAP radiometer observations with the Sentinel-1 backscatter. Each 5 cm test record was matched to the retrieval of its own Sentinel-1 scene (acquisition within 1 h of the record) at the cell whose center is nearest to the station. On the 11,395 records at 172 sites with a 1 km retrieval that the product flags as of recommended quality (January 2016 to June 2026), the RMSE of the product is 0.0818 $m^3/m^3$ (ubRMSE 0.0816 $m^3/m^3$, bias −0.0054 $m^3/m^3$), against 0.0635 $m^3/m^3$ for CCMT-WB (ubRMSE 0.0629 $m^3/m^3$, bias +0.0091 $m^3/m^3$; CCMT-WB minus product −0.0183 $m^3/m^3$ [−0.0236, −0.0122]). At 3 km (10,877 records at 153 sites), the RMSE of the product is 0.0748 $m^3/m^3$ (ubRMSE 0.0747 $m^3/m^3$, bias −0.0046 $m^3/m^3$), against 0.0621 $m^3/m^3$ for CCMT-WB (ubRMSE 0.0612 $m^3/m^3$, bias +0.0102 $m^3/m^3$; −0.0128 $m^3/m^3$ [−0.0189, −0.0069]). The within-station correlation of CCMT-WB is 0.75 on both record sets, against 0.47 for the 1 km and 0.52 for the 3 km product, and its change correlation is 0.70 and 0.69, against 0.39 and 0.46. On these records RF and XGBoost have a lower RMSE than CCMT-WB (0.0624 and 0.0629 $m^3/m^3$ on the 1 km records; 0.0607 and 0.0610 $m^3/m^3$ on the 3 km records), and the intervals of the four differences include zero (CCMT-WB minus RF: +0.0011 $m^3/m^3$ [−0.0008, +0.0029] and +0.0013 $m^3/m^3$ [−0.0007, +0.0032]; CCMT-WB minus XGBoost: +0.0006 $m^3/m^3$ [−0.0011, +0.0023] and +0.0011 $m^3/m^3$ [−0.0007, +0.0029]). On all valid retrievals, including those not flagged as recommended, the RMSE of the product is 0.1151 $m^3/m^3$ at 1 km (25,051 records at 251 sites) and 0.1144 $m^3/m^3$ at 3 km (26,233 records at 253 sites), against 0.0779 and 0.0781 $m^3/m^3$ for CCMT-WB (−0.0372 $m^3/m^3$ [−0.0456, −0.0302] and −0.0363 $m^3/m^3$ [−0.0500, −0.0245]). Two limits apply to this comparison. The retrieval refers to the SMAP overpass, which lies up to about a day and a half from the Sentinel-1 acquisition (median 12 h); on the 12,690 records whose 1 km retrieval has a SMAP overpass within 12 h of the acquisition, the RMSE is 0.1202 $m^3/m^3$ for the product and 0.0833 $m^3/m^3$ for CCMT-WB. A point observation is compared with a 1 km or 3 km cell, and, as for ERA5-Land and SMAP Level-4, the product is not calibrated to in situ records, whereas the four methods are trained on records of this kind.

**Table S7.** Accuracy of the four methods, ERA5-Land, SMAP Level-4, SMAP-HydroBlocks and SMAP/Sentinel-1 on the test records.

| Depth (cm) | Records / sites | Estimate | RMSE | ubRMSE | Bias | Within-station r |
| --- | --- | --- | --- | --- | --- | --- |
| 5 | 47,213 / 303 | CCMT | 0.0784 | 0.0780 | +0.0078 | 0.7403 |
| | | **CCMT-WB** | **0.0781** | **0.0779** | **+0.0057** | **0.7467** |
| | | Random Forest (100 trees) | 0.0786 | 0.0784 | +0.0046 | 0.7482 |
| | | XGBoost | 0.0789 | 0.0787 | +0.0058 | 0.7522 |
| | | ERA5-Land | 0.1300 | 0.1043 | +0.0775 | 0.6534 |
| | | SMAP Level-4 | 0.0907 | 0.0892 | +0.0167 | 0.6120 |
| 20 | 27,670 / 194 | CCMT | 0.0848 | 0.0829 | +0.0176 | 0.7075 |
| | | **CCMT-WB** | **0.0838** | **0.0821** | **+0.0170** | **0.7130** |
| | | Random Forest (100 trees) | 0.0881 | 0.0854 | +0.0217 | 0.7212 |
| | | XGBoost | 0.0868 | 0.0846 | +0.0194 | 0.7221 |
| | | ERA5-Land | 0.1436 | 0.1154 | +0.0856 | 0.6740 |
| | | SMAP Level-4 | 0.1160 | 0.1092 | +0.0390 | 0.6094 |
| 50 | 16,718 / 102 | CCMT | 0.0960 | 0.0941 | +0.0192 | 0.6486 |
| | | **CCMT-WB** | **0.0950** | **0.0932** | **+0.0185** | **0.6557** |
| | | Random Forest (100 trees) | 0.0991 | 0.0949 | +0.0285 | 0.6433 |
| | | XGBoost | 0.0990 | 0.0944 | +0.0298 | 0.6412 |
| | | ERA5-Land | 0.1526 | 0.1351 | +0.0710 | 0.6162 |
| | | SMAP Level-4 | 0.1241 | 0.1219 | +0.0230 | 0.5714 |
| 5[a] | 5,917 / 119 | CCMT | 0.0616 | 0.0615 | +0.0027 | 0.7958 |
| | | **CCMT-WB** | **0.0602** | **0.0601** | **+0.0017** | **0.8039** |
| | | Random Forest (100 trees) | 0.0626 | 0.0625 | −0.0027 | 0.8029 |
| | | XGBoost | 0.0614 | 0.0614 | −0.0004 | 0.8081 |
| | | ERA5-Land | 0.1187 | 0.0987 | +0.0659 | 0.7243 |
| | | SMAP Level-4 | 0.0850 | 0.0848 | +0.0050 | 0.6839 |
| | | SMAP-HydroBlocks | 0.0728 | 0.0713 | −0.0145 | 0.7094 |
| 5[b] | 11,395 / 172 | CCMT | 0.0639 | 0.0629 | +0.0108 | 0.7440 |
| | | **CCMT-WB** | **0.0635** | **0.0629** | **+0.0091** | **0.7515** |
| | | Random Forest (100 trees) | 0.0624 | 0.0622 | +0.0059 | 0.7559 |
| | | XGBoost | 0.0629 | 0.0624 | +0.0084 | 0.7575 |
| | | ERA5-Land | 0.1117 | 0.0921 | +0.0632 | 0.6475 |
| | | SMAP Level-4 | 0.0804 | 0.0781 | +0.0193 | 0.6259 |
| | | SMAP/Sentinel-1 (1 km) | 0.0818 | 0.0816 | −0.0054 | 0.4718 |

| Depth (cm) | Records / sites | Estimate | RMSE | ubRMSE | Bias | Within-station r |
| --- | --- | --- | --- | --- | --- | --- |
| 5[c] | 10,877 / 153 | CCMT | 0.0624 | 0.0612 | +0.0120 | 0.7439 |
| | | **CCMT-WB** | **0.0621** | **0.0612** | **+0.0102** | **0.7495** |
| | | Random Forest (100 trees) | 0.0607 | 0.0602 | +0.0077 | 0.7522 |
| | | XGBoost | 0.0610 | 0.0601 | +0.0104 | 0.7549 |
| | | ERA5-Land | 0.1123 | 0.0932 | +0.0627 | 0.6464 |
| | | SMAP Level-4 | 0.0792 | 0.0765 | +0.0204 | 0.6308 |
| | | SMAP/Sentinel-1 (3 km) | 0.0748 | 0.0747 | −0.0046 | 0.5172 |

RMSE, ubRMSE and bias are in $m^3/m^3$. The first three blocks comprise the test records for which ERA5-Land and SMAP Level-4 both have a value. ERA5-Land layers 1, 2 and 3 (0–7, 7–28 and 28–100 cm) are compared with the 5, 20 and 50 cm observations, and the SMAP Level-4 surface layer (0–5 cm) with the 5 cm and its root-zone layer (0–100 cm) with the 20 and 50 cm observations. Both products are taken at their grid cell containing the station, as the daily aggregate of ERA5-Land and the mean of the eight 3-hourly SMAP Level-4 fields of the UTC day of the record. [a] Records of the 5 cm block in the conterminous United States (January 2016 to December 2019) for which SMAP-HydroBlocks also has a value, taken at its 30-m cell containing the station on the same UTC day. [b] Records of the 5 cm block (January 2016 to June 2026) with a SMAP/Sentinel-1 retrieval of recommended quality at 1 km: the retrieval of the Sentinel-1 scene of the record (acquisition within 1 h of the record), taken at the cell whose center is nearest to the station. [c] The same at 3 km. Bold rows identify CCMT-WB; Random Forest and XGBoost are those of Table III of the main article.

## Text S10. Prediction intervals

Table S8 compares the two measures of uncertainty on the test set. The standard deviation of the 25 models is about one third of the error: its root mean square is 0.0232, 0.0303 and 0.0337 $m^3/m^3$ at 5, 20 and 50 cm, against RMSEs of 0.0784, 0.0829 and 0.0976 $m^3/m^3$ (ratios 3.4 [3.1, 3.6], 2.7 [2.5, 3.1] and 2.9 [2.6, 3.3]). An interval of ±1.96 standard deviations, nominally 95% for a normally distributed error, contains 43%, 48% and 43% of the test observations, and an interval of ±1.645 standard deviations contains 36%, 41% and 35%. The standard deviation of the models thus measures their agreement with one another, not the error of the estimate; the station offsets, which are largely common to the models and methods (Text S8), alone exceed it (0.0628, 0.0693 and 0.0850 $m^3/m^3$). The constant-width intervals fixed from the training-set OOF errors have half-widths of 0.119, 0.139 and 0.155 $m^3/m^3$ at the 90% level and 0.145, 0.167 and 0.183 $m^3/m^3$ at the 95% level. On the test set, the 90% intervals contain 89.5% [87.2, 91.5], 92.7% [90.1, 94.8] and 90.5% [85.4, 94.6] of the observations at 5, 20 and 50 cm, and the 95% intervals contain 94.2% [92.6, 95.5], 96.6% [95.3, 97.8] and 94.7% [91.0, 97.4]. Coverage is at the nominal level at 5 and 50 cm and slightly above it at 20 cm. These intervals have one width per depth and are calibrated only on average: at 5 cm the 90% interval contains 97% of the test observations in the third of the records with the smallest standard deviation of the models and 80% in the third with the largest.

**Table S8.** Standard deviation of the 25 CCMT-WB models and empirical prediction intervals calibrated on out-of-fold absolute residuals, evaluated on the test set.

| Depth (cm) | Test RMSE | RMS SD of the 25 models | RMSE / SD | Nominal level (SD interval) | Coverage of the SD interval (%) | Interval half-width | Test coverage of the empirical interval (%) |
| --- | --- | --- | --- | --- | --- | --- | --- |
| 5 | 0.0784 | 0.0232 | 3.4 [3.1, 3.6] | 90% (±1.645 SD) | 36.4 [33.1, 39.7] | 0.119 | 89.5 [87.2, 91.5] |
| | | | | 95% (±1.96 SD) | 42.9 [39.2, 46.6] | 0.145 | 94.2 [92.6, 95.5] |
| 20 | 0.0829 | 0.0303 | 2.7 [2.5, 3.1] | 90% (±1.645 SD) | 41.0 [35.4, 47.1] | 0.139 | 92.7 [90.1, 94.8] |
| | | | | 95% (±1.96 SD) | 48.5 [42.5, 54.8] | 0.167 | 96.6 [95.3, 97.8] |
| 50 | 0.0976 | 0.0337 | 2.9 [2.6, 3.3] | 90% (±1.645 SD) | 35.5 [28.6, 43.2] | 0.155 | 90.5 [85.4, 94.6] |
| | | | | 95% (±1.96 SD) | 42.6 [35.3, 50.5] | 0.183 | 94.7 [91.0, 97.4] |

RMSE, standard deviation (SD) and half-widths are in $m^3/m^3$. RMSE / SD is the test RMSE divided by the root mean square of the SD of the 25 models. Coverage is the percentage of test observations within the interval. The half-widths of the empirical intervals are fixed from the absolute residuals of the training-set OOF records (215,686, 135,324 and 74,486 records at 5, 20 and 50 cm) and applied to the test estimates (Text S4). Brackets give 95% site-bootstrap intervals.